\PassOptionsToPackage{framemethod=tikz}{mdframed}
\documentclass[11pt,letterpaper,onecolumn]{arXiv-2605.19597v1/hunyuan_arxiv}
\renewcommand{\absfont}{\normalfont\linespread{1.2}\fontsize{10}{12}\selectfont}

\graphicspath{{}{arXiv-2605.19597v1/}}

\usepackage[authoryear,sort&compress,round]{natbib}
\usepackage[most,breakable,skins]{tcolorbox}
\tcbuselibrary{skins,breakable}
\usepackage{microtype}
\usepackage{wrapfig}
\usepackage{listings}

\usepackage{booktabs}
\usepackage{tabularx}
\usepackage{array}
\usepackage{multirow}
\usepackage{tikz}
\usetikzlibrary{
    arrows.meta,
    positioning,
    fit,
    calc,
    backgrounds
}

\newtcblisting{toolcall}{
    listing only,
    listing options={
        basicstyle=\small\rmfamily,
        columns=fullflexible,
        keepspaces=true,
        breaklines=true,
        breakatwhitespace=false
    },
    colback=gray!5,
    colframe=gray!30,
    boxrule=0.4pt,
    arc=1pt,
    left=6pt,
    right=6pt,
    top=1pt,
    bottom=1pt,
    before skip=4pt,
    after skip=4pt
}

\let\cite\citep

\usepackage{amsmath,amsfonts,amssymb,amsthm}
\usepackage{booktabs,array,tabularx,multirow,ragged2e,xcolor}
\usepackage{tikz}
\usetikzlibrary{arrows.meta,positioning,shapes.geometric,fit,backgrounds,calc}
\usepackage[most]{tcolorbox}

\definecolor{exposeRed}{HTML}{B91C1C}
\definecolor{exploitAmber}{HTML}{B7791F}
\definecolor{misleadBlue}{HTML}{1D4ED8}
\definecolor{judgeBlue}{HTML}{1D4ED8}
\definecolor{softGray}{HTML}{F3F4F6}
\definecolor{borderGray}{HTML}{CBD5E1}
\definecolor{codeBg}{HTML}{F8FAFC}
\definecolor{codeFrame}{HTML}{D5DDE8}
\definecolor{codeTitleBg}{HTML}{EEF4FF}
\definecolor{codeTitleText}{HTML}{1E3A8A}
\definecolor{codeAccent}{HTML}{2563EB}
\definecolor{tableHeadBg}{HTML}{EAF1F8}
\definecolor{tableBandBg}{HTML}{F7FAFC}
\definecolor{tableGroupBg}{HTML}{F1F5F9}
\definecolor{tableRule}{HTML}{94A3B8}
\definecolor{tableText}{HTML}{1F2937}

\usepackage{enumitem}
\setlist[itemize]{leftmargin=*}
\setlist[enumerate]{leftmargin=*}

\theoremstyle{definition}

\newcommand{\tablefont}{\small\color{tableText}\renewcommand{\arraystretch}{1.12}}
\newcommand{\tableheader}{\rowcolor{tableHeadBg}}
\newcommand{\tablegroup}[2]{\rowcolor{tableGroupBg}\multicolumn{#1}{l}{\itshape #2}}

\newsavebox{\fullwidthbox}
\newlength{\fullwidthnarrow}
\newlength{\fullwidthwide}

\AtBeginEnvironment{tabular}{\arrayrulecolor{tableRule}}
\AtBeginEnvironment{tabularx}{\arrayrulecolor{tableRule}}

\newtcblisting{boxedcode}[1][]{
  enhanced,
  listing only,
  listing engine=listings,
  breakable,
  width=0.88\textwidth,
  center,
  colback=codeBg,
  colframe=codeFrame,
  colbacktitle=codeTitleBg,
  coltitle=codeTitleText,
  fonttitle=\sffamily\bfseries\footnotesize,
  boxrule=0.45pt,
  arc=2pt,
  borderline west={2pt}{0pt}{codeAccent},
  left=9pt,
  right=9pt,
  top=7pt,
  bottom=7pt,
  before skip=8pt,
  after skip=10pt,
  listing options={
    basicstyle=\ttfamily\scriptsize\color{black!82},
    breaklines=true,
    columns=fullflexible,
    keepspaces=true,
    showstringspaces=false
  },
  #1
}

\AtBeginDocument{%
  \setlength{\parindent}{0pt}%
  \setlength{\parskip}{0.6\baselineskip plus 2pt}%
}

\makeatletter
\renewcommand{\abscontent}{}
\renewenvironment{abstract}
  {\begin{tcolorbox}[
      colback=gblue9!5,
      colframe=gblue9!5,
      boxrule=0pt,
      arc=6pt,
      left=8pt,right=8pt,
      top=6pt,bottom=6pt,
      breakable]
   \absfont}
  {\end{tcolorbox}\par\bigskip}
\makeatother

\usepackage{amsmath,amsfonts,bm}

\def\eqref#1{equation~\ref{#1}}

\def\1{\bm{1}}

\DeclareMathAlphabet{\mathsfit}{\encodingdefault}{\sfdefault}{m}{sl}
\SetMathAlphabet{\mathsfit}{bold}{\encodingdefault}{\sfdefault}{bx}{n}

\usepackage{fvextra}
\usepackage{hyperref}
\usepackage{longtable}
\usepackage{fontawesome5}
\usepackage{microtype}
\usepackage{booktabs}
\usepackage{pifont}
\usepackage{multirow}
\usepackage{xspace}
\usepackage{color}
\usepackage{adjustbox}
\usepackage[edges]{forest}
\usepackage{amssymb}
\usepackage{amsfonts}
\usepackage{tabularx}
\usepackage{tikz}
\usepackage{makecell}
\usepackage{caption}
\usepackage{subcaption}
\usepackage{amsmath}
\usepackage{iftex}
\ifPDFTeX
\usepackage[utf8]{inputenc}
\usepackage[T1]{fontenc}
\usepackage{CJKutf8}

\DeclareUnicodeCharacter{2018}{`}%
\DeclareUnicodeCharacter{2019}{'}%
\DeclareUnicodeCharacter{201C}{``}%
\DeclareUnicodeCharacter{201D}{''}%
\DeclareUnicodeCharacter{2013}{--}%
\DeclareUnicodeCharacter{2014}{---}%
\DeclareUnicodeCharacter{2011}{-}%
\DeclareUnicodeCharacter{2026}{\ldots}%
\DeclareUnicodeCharacter{2022}{\textbullet}%
\DeclareUnicodeCharacter{25CF}{\textbullet}%
\DeclareUnicodeCharacter{2192}{\ensuremath{\rightarrow}}%
\DeclareUnicodeCharacter{00B7}{\textperiodcentered}%
\DeclareUnicodeCharacter{00BB}{\guillemotright}%
\DeclareUnicodeCharacter{00D7}{\ensuremath{\times}}%
\DeclareUnicodeCharacter{00B0}{\textdegree}%
\DeclareUnicodeCharacter{00B1}{\ensuremath{\pm}}%
\DeclareUnicodeCharacter{00F7}{\ensuremath{\div}}%
\DeclareUnicodeCharacter{00BA}{\textordmasculine}%
\DeclareUnicodeCharacter{00E9}{\'e}%
\DeclareUnicodeCharacter{200C}{}%
\else
\usepackage{fontspec}
\newenvironment{CJK*}[2]{}{}

\fi

\usepackage{url}
\expandafter\def\expandafter\UrlBreaks\expandafter{\UrlBreaks\do\-}
\usepackage{nicefrac}
\usepackage{xcolor}
\usepackage[normalem]{ulem}
\usepackage[most]{tcolorbox}
\usepackage{colortbl}
\IfFileExists{bclogo.sty}{\usepackage[tikz]{bclogo}}{}
\usepackage{wrapfig}
\usepackage{float}
\usepackage{placeins}
\usepackage{enumitem}
\usepackage{ifthen}
\ifdefined\directlua
  \IfFileExists{emoji.sty}{\usepackage{emoji}}{}
\fi

\usepackage{listings}
\usepackage{xparse}
\ExplSyntaxOn

\NewDocumentCommand{\gradientcell}{m}{
    \fp_set:Nn \l_tmpa_fp {#1}
    \fp_compare:nTF {\l_tmpa_fp > 20} {
        \cellcolor{green!60!yellow!\fp_eval:n{(\l_tmpa_fp-20)*2}!white}#1
    }{
        \fp_compare:nTF {\l_tmpa_fp > 10} {
            \cellcolor{yellow!60!red!\fp_eval:n{(\l_tmpa_fp-10)*3}!white}#1
        }{
            \cellcolor{red!\fp_eval:n{\l_tmpa_fp*5}!white}#1
        }
    }
}
\ExplSyntaxOff

\definecolor{deepred}{RGB}{230,101,101}
\definecolor{mygrey}{RGB}{105,105,105}

\usetikzlibrary{arrows.meta,positioning,fit,backgrounds,calc}

\renewcommand{\thefootnote}{\fnsymbol{footnote}}

\usepackage[scale=0.9]{tgheros}

\ifPDFTeX
  
\else
  \newfontfamily\zhfont{FandolSong-Regular.otf}
  
\fi

\definecolor{jBlue}{HTML}{2B4C7E}

\definecolor{jBlueMid}{HTML}{4A6B9C}
\definecolor{jBlueSoft}{HTML}{DCE4EE}
\definecolor{jBlueTint}{HTML}{F3F6FA}
\definecolor{jTeal}{HTML}{2E6B62}
\definecolor{jTealSoft}{HTML}{E1ECEA}
\definecolor{jAmber}{HTML}{8F6226}
\definecolor{jAmberSoft}{HTML}{F5ECE0}
\definecolor{jCoral}{HTML}{943B3B}
\definecolor{jCoralSoft}{HTML}{F4E3E3}
\definecolor{jPlum}{HTML}{5B4970}
\definecolor{jPlumSoft}{HTML}{EAE6F0}
\definecolor{jSlate}{HTML}{475569}
\definecolor{jSlateSoft}{HTML}{E2E8F0}
\definecolor{jInk}{HTML}{1E293B}
\definecolor{jPaper}{HTML}{F8FAFC}

\definecolor{oursRow}{HTML}{EDF2F7}
\definecolor{tbdText}{HTML}{94A3B8}

\definecolor{jBrand}{HTML}{2B4C7E}
\definecolor{jMarkLight}{HTML}{C3D0E0}
\definecolor{jMarkDeep}{HTML}{4B3D63}
\definecolor{jBarGray}{HTML}{D4DAE2}
\definecolor{jAccent}{HTML}{486591}

\newcommand{\oursrow}{\rowcolor{oursRow}}

\usepackage{pifont}
\newcommand{\cmark}{\textcolor{teal!80!black}{\ding{51}}}
\newcommand{\xmark}{\textcolor{gray!50}{\ding{55}}}
\newtcolorbox{takeaway}[1][]{
  enhanced, breakable,
  colback=jBlueTint, colframe=jBlueTint,
  borderline west={2.2pt}{0pt}{jBlue},
  arc=2pt, boxrule=0pt,
  left=9pt, right=9pt, top=5pt, bottom=5pt,
  before skip=6pt, after skip=8pt,
  fontupper=\small, #1
}

\ifPDFTeX
  \IfFileExists{t1qtm.fd}{%
    \newcommand{\tikztimes}{\fontfamily{qtm}\selectfont}%
  }{%
    \newcommand{\tikztimes}{\fontfamily{ptm}\selectfont}%
  }
\else
  \IfFontExistsTF{Times New Roman}{%
    \newfontfamily\tikztimesfont{Times New Roman}%
  }{%
    \IfFontExistsTF{texgyretermes-regular.otf}{%
      \newfontfamily\tikztimesfont{texgyretermes}[%
        Extension=.otf,%
        UprightFont=*-regular,%
        BoldFont=*-bold,%
        ItalicFont=*-italic,%
        BoldItalicFont=*-bolditalic]%
    }{%
      \newfontfamily\tikztimesfont{TeX Gyre Termes}%
    }%
  }
  \newcommand{\tikztimes}{\tikztimesfont}
\fi

\tikzset{
  every picture/.append style={execute at begin picture={\tikztimes}},
  every node/.append style={execute at begin node={\tikztimes}},
  jnode/.style={rounded corners=2.5pt, draw=#1!85!black, fill=#1!6, line width=0.6pt,
                align=center, font=\small\tikztimes, inner sep=4pt},
  jnode/.default=jBlue,
  jarrow/.style={-{Stealth[length=2.2mm]}, line width=0.7pt, draw=jInk!75},
  jdash/.style={-{Stealth[length=2mm]}, line width=0.6pt, draw=jSlate, dashed},
  jlabel/.style={font=\scriptsize\tikztimes, text=jInk!80},
  jtag/.style={rounded corners=2pt, fill=#1, text=white, font=\scriptsize\bfseries\tikztimes,
               inner xsep=3pt, inner ysep=1.5pt},
  jtag/.default=jBlue,
}

\newtcolorbox{exchangebox}[1]{enhanced, colback=jPaper, colframe=jSlateSoft, colbacktitle=jSlateSoft,
  coltitle=jInk, fonttitle=\small\bfseries, boxrule=0.5pt, arc=2pt, left=5pt, right=5pt, top=3pt, bottom=3pt, title={#1}}

\title{Chronicle: A Unified Data, Post-Training, and Evaluation Framework for Real-Time Dual-Brain Voice Agents}

\makeatletter
\renewcommand\AB@affilsepx{\quad \protect\Affilfont}
\makeatother

\author[1 *]{Yangzhuo Li}
\author[2 *]{Yifu Chen}
\author[2 *]{Shengpeng Ji}
\author[3]{Shangyue Jia}
\author[1]{Hongchen Pan}
\author[2]{Changhao Pan}
\author[2]{Jingyu Lu}
\author[2]{Tianle Liang}
\author[1]{Haorong Ying}
\author[2]{Wenrui Liu}
\author[4]{Sitong Cheng}
\author[5]{Fei Liu}
\author[2]{Zhou Zhao}
\author[3]{Liumeng Xue}
\author[1 \dag]{Lin Li}
\author[1 \dag]{Qingyang Hong}
\affil[1]{Xiamen University}
\affil[2]{Zhejiang University}
\affil[3]{Nanjing University\protect\\}
\affil[4]{Hong Kong University of Science and Technology}
\affil[5]{University of Science and Technology of China\protect\\[0.35em]{\normalfont\small\texttt{liyangzhuo49@gmail.com}}}
\begin{document}

\maketitle
\begingroup
\renewcommand\thefootnote{\fnsymbol{footnote}}
\footnotetext[1]{Equal contribution.}
\footnotetext[2]{Corresponding authors.}
\endgroup

\begin{abstract}
We introduce \textbf{Chronicle} and \textbf{WavAgentBench}, a unified data synthesis, post-training, and evaluation framework for voice agents that coordinate a real-time full-duplex front-brain with an asynchronous generalist back-brain.
\textbf{WavAgentBench} comprises 1,007 live sandbox instances (749 single-turn snapshots and 258 end-to-end tasks) across code and generalist domains; through a harness-agnostic design, it enables decoupled evaluation of standalone front-brains, single-harness cross-model generalization, and full system performance across direct chat, local tool use, and asynchronous delegation.
For data construction, we build a live-execution closed-loop collection pipeline that decouples offline user behavior specifications encoding task constraints, knowledge boundaries, and dependency-gated nodes from an online agentic user simulator equipped with read-only environment perception, asynchronous timing decisions, and first-person appraisal to generate real-time spoken instructions in live sandboxes, while further exploring a node-free simulated back-brain for low-resource training.
We also explore a multi-stage post-training pipeline spanning mixed SFT and online RL, combining Predicate Graph process rewards with Sibling Branching counterfactual replay to address sparse terminal credit assignment, node-criticality differentiation, and fatal delegation error attribution across heterogeneous harnesses.
Post-trained models substantially outperform their base models and match frontier closed-source realtime voice models on WavAgentBench while preserving foundational spoken and full-duplex capabilities.
Finally, we conduct systematic attribution analyses over trajectory synthesis paradigms, role pools, SFT data composition, harness protocols, and RL mechanisms, and open-source the complete framework, benchmark, data, and model weights. The release is available at \url{https://github.com/NARUTO-2024/Chronicle}. The Research Project is available at \url{https://naruto-2024.github.io/chronicle.github.io/}.
\end{abstract}


\suppressfloats[t]
\section{Introduction}
\label{sec:introduction}
Large language models (LLMs) are rapidly evolving from turn-based QA systems into generalist agents that perceive environments, invoke tools, and execute long-horizon tasks such as programming and workflow automation~\citep{yao2023reactsynergizingreasoningacting,yang2024sweagentagentcomputerinterfacesenable}. Natural human--AI collaboration requires three capabilities simultaneously: (1)~continuous multimodal perception across speech, vision, and screen content~\citep{huang2026duplexomnirealtimelisteningseeing}; (2)~low-latency, full-duplex interaction supporting barge-in and immediate feedback~\citep{defossez2024moshispeechtextfoundationmodel}; and (3)~deep reasoning, planning, and reliable tool execution. However, real-time interaction and complex execution conflict: turn-based interaction blocks the user during reasoning and tool execution, whereas assigning both full-duplex interaction and long-horizon tasks to a monolithic model creates an acute tension between responsiveness and reasoning depth~\citep{li-etal-2026-dual}. To resolve this, a decoupled dual-brain architecture separates real-time interaction from asynchronous execution~\citep{orantqing2026multimodalduplexinteractionagent,antgroup2026realtimevenusfullduplexinteractionasynchronous}: a full-duplex multimodal \textbf{front-brain} continuously perceives user speech and autonomously decides when to listen, speak, yield to interruptions, or dispatch tasks, while generalist agents such as Codex and Claude Code serve as the \textbf{back-brain}, asynchronously executing complex reasoning, tool calls, and environment manipulation. Both are bridged by a \textbf{coordination runtime (harness)} handling task scheduling and asynchronous message passing. This decoupling keeps the back-brain plug-and-play, enabling the system to evolve alongside frontier generalist agents without retraining.
\begin{figure}[t]
    \centering
    \includegraphics[width=0.98\linewidth]{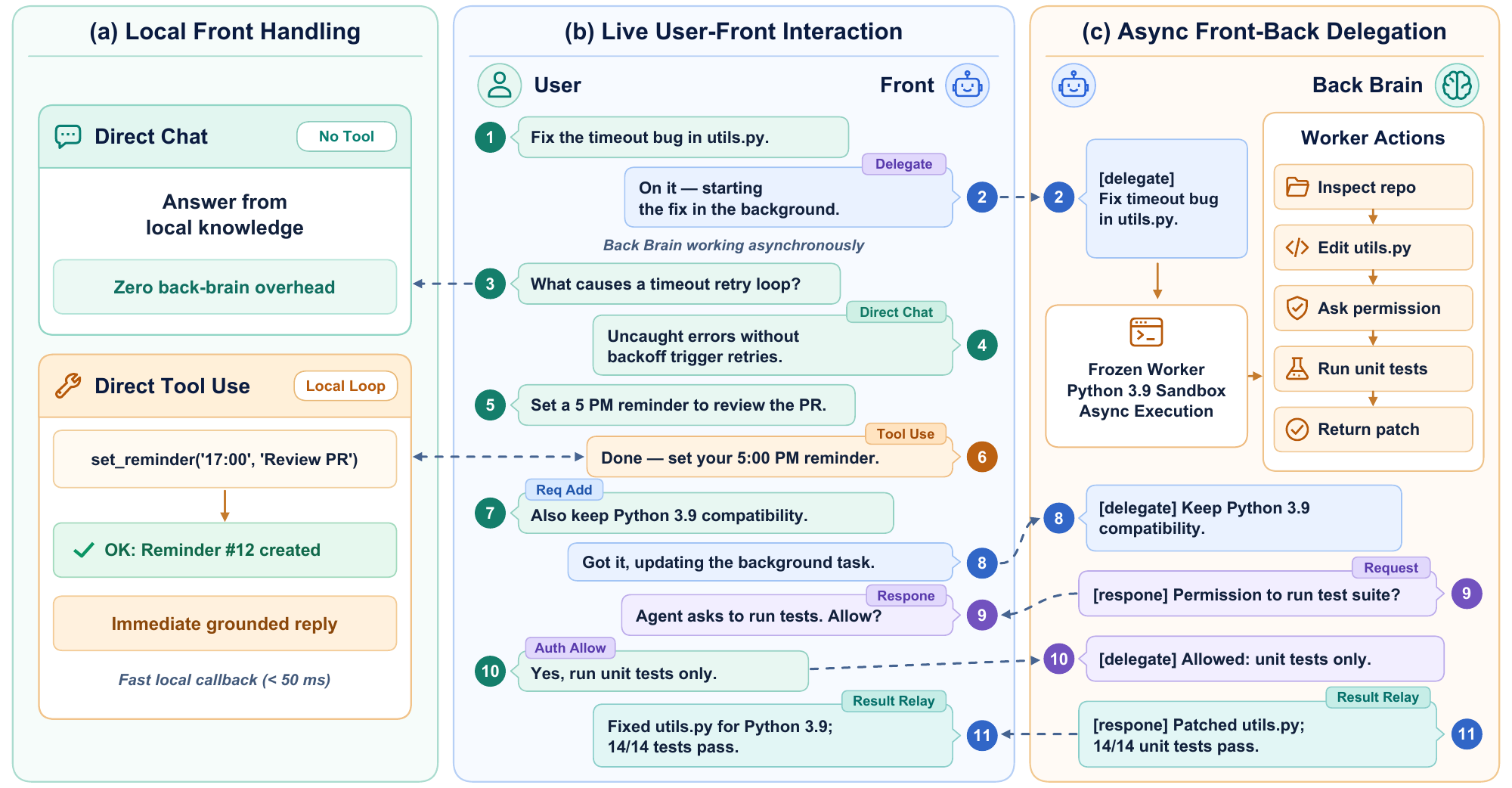}
    \caption{During full-duplex dual-brain collaboration, the front-brain asynchronously delegates a bug-fixing task to the back-brain while handling mid-task direct chat, local tool use, requirement updates, permission approval, and result relay in real time.}
    \label{fig:walkthrough}
\end{figure}

As shown in Figure~\ref{fig:walkthrough}, in realistic long-horizon collaboration, however, the front-brain \textbf{must master two core capabilities: hierarchical routing and asynchronous bidirectional mediation.} Specifically, hierarchical routing requires a two-stage decision for each user input: (1)~\textbf{distinguishing direct chat from task execution} based on whether the utterance can be answered directly from internal knowledge or requires external action; and (2)~within task execution, \textbf{distinguishing direct local tool use from asynchronous back-brain delegation} based on local tool availability, multi-step execution complexity, and deliverable requirements. Lightweight operations resolvable by local business tools should be handled locally, whereas tasks requiring multi-step planning, complex environment interaction, or strict deliverable quality must be delegated asynchronously to the back-brain. Once a task is delegated, the front-brain must continuously maintain consistency across the user's latest requirements, the backend's ground-truth execution state, and its own known context. Across realistic task workflows, it must recognize user-initiated operations (such as requirement edits, status queries, and task cancellations) and translate them via the harness into backend coordination commands; conversely, it must faithfully relay asynchronous progress updates, execution outcomes, failures, and blocking requests (clarifications or permission approvals) to the user, and convey the user's spoken responses back to the backend. While this real-time collaborative capability directly determines the usability of dual-brain systems, systematically post-training and reliably evaluating the front-brain still faces three core bottlenecks:

\textbf{1) Lack of a benchmark that unifies dual-brain front-brain behaviors and supports fair cross-system comparison in live environments.} On the one hand, prior work has yet to define routing boundaries across the front-brain's interaction modes, nor specify post-delegation bidirectional mediation behaviors and their corresponding backend actions. Existing benchmarks cover only isolated slices: Full-Duplex-Bench~v3~\citep{lin2026fullduplexbenchv3benchmarkingtooluse} focuses on monolithic tool calling, while $\tau$-Voice~\citep{ray2026tauvoicebenchmarkingfullduplexvoice} benchmarks emphasize final outcomes alone. Moreover, apart from $\tau$-Voice, existing benchmarks largely lack executable tasks in live sandboxes with deterministic verification, preventing objective evaluation of task completion over real code repositories, filesystems, and business databases. On the other hand, dual-brain systems adopt starkly different harnesses ~\citep{orantqing2026multimodalduplexinteractionagent,ji2025wavtokenizerefficientacousticdiscrete,antgroup2026realtimevenusfullduplexinteractionasynchronous,li2026amphionliveopensourcefullduplexvoice}(e.g., raw utterance forwarding, front-brain summarization, or mid-brain mediation), confounding front-brain capability with harness design~\citep{shen2026duplexagentrsirecursiveharnessimprovement} and preventing fair head-to-head comparison.

\textbf{2) Absence of a systematic data construction methodology and ungrounded static trajectories.} Existing dual-brain efforts (such as Gander) predominantly rely on LLMs to synthesize static multi-turn dialogue scripts, leaving training data detached from live execution environments and deterministic verification signals. Such static trajectories neither capture asynchronous backend timing, live execution feedback, or blocking exceptions, nor provide objective indicators of task completion. However, scalable data collection cannot rely continuously on costly, non-reproducible human participation, while conventional turn-by-turn text simulators~\citep{yao2024taubenchbenchmarktoolagentuserinteraction,barres2025tau2benchevaluatingconversationalagents} can neither actively monitor environment changes nor make autonomous asynchronous decisions in response to system queries (such as waiting, barging in, or handling ad-hoc backend requests). Bridging this gap therefore requires a high-fidelity user simulator paired with a live-execution data collection pipeline closing the loop with the back-brain.
\begin{figure}[t]
    \centering
    \includegraphics[width=0.98\linewidth]{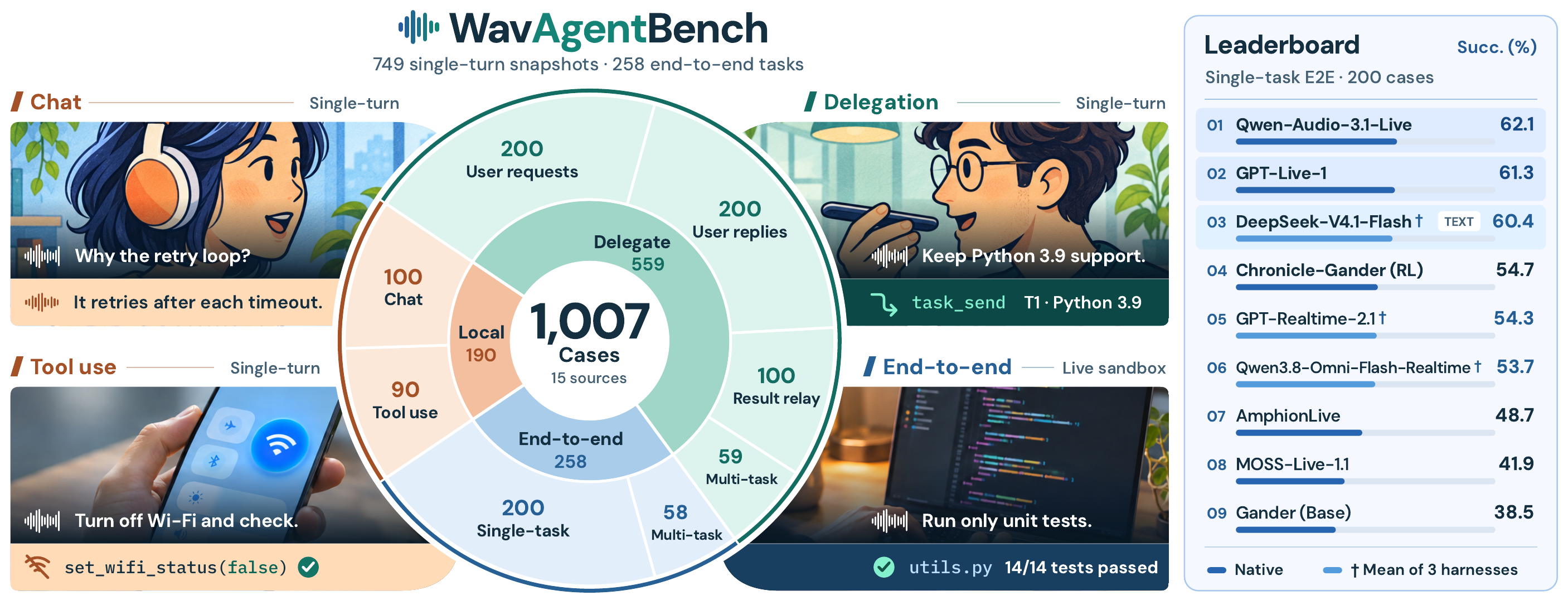}
    \caption{Overview of \textbf{WavAgentBench}, comprising 1,007 live-sandbox cases across 749 single-turn snapshots and 258 end-to-end tasks from 15 sources, alongside the 200-case Single-Task E2E \textbf{Succ.} leaderboard for nine representative dual-brain systems.}
    \label{fig:WavAgentBench}
\end{figure}

\textbf{3) Limited post-training recipe exploration beyond SFT.} Existing dual-brain training largely stops at offline supervised fine-tuning (SFT), bounded by static trajectory distributions and struggling to cover sensitive routing boundaries and dynamic interactions, calling for a systematic post-training recipe spanning data composition, multi-stage SFT, and online RL. Duopra has explored full-duplex reinforcement learning~\citep{chen2026duoprafullduplexconversationfullduplex}. However, optimizing long-horizon dual-brain policies via online RL faces three obstacles: i)~sparse terminal signals and difficult credit assignment~\citep{feng2025groupingrouppolicyoptimizationllm}; ii)~naive turn-level scoring failing to distinguish pivotal delegation nodes from routine turns; and iii)~an inability to pinpoint the erroneous delegation turn upon failure for correction.

To address these bottlenecks, we present a framework for agentic interaction in dual-brain front-brains:

\begin{table}[t!]
\centering
\caption{Comparison of voice-agent benchmarks and dual-brain systems across benchmark design, data pipeline (user behavior specifications, agentic user simulation, and live-sandbox), and RL post-training (RL and simulated back-brain efficiency). ``--'' denotes dimensions outside a work's scope.}
\label{tab:appendix_system_benchmark_comparison}
\vspace{2pt}
\tablefont
\setlength{\tabcolsep}{4.0pt}
\renewcommand{\arraystretch}{1.08}
\resizebox{\linewidth}{!}{%
\begin{tabular}{l cccc ccc cc}
\toprule
\tableheader
 & \multicolumn{4}{c}{\textbf{Benchmark}} & \multicolumn{3}{c}{\textbf{Data Pipeline}} & \multicolumn{2}{c}{\textbf{RL Post-Training}} \\
\cmidrule(lr){2-5}\cmidrule(lr){6-8}\cmidrule(lr){9-10}
\tableheader
\textbf{Benchmark / System} & \textbf{Delegate} & \textbf{Sandbox} & \textbf{Multi-Task} & \textbf{Harness-Agn.} & \textbf{User Spec.} & \textbf{Agentic Sim.} & \textbf{Live Rollout} & \textbf{RL} & \textbf{Sim.\ Back-Brain} \\
\midrule
\oursrow
\textbf{WavAgentBench} & \cmark & \cmark & \cmark & \cmark & \cmark & \cmark & \cmark & \cmark & \cmark \\
\midrule
\tablegroup{10}{\textbf{Voice-Agent \& Dual-Brain Benchmarks}} \\
VoiceAgentBench~\citep{jain2026voiceagentbenchvoiceassistantsready} & \xmark & \xmark & \xmark & \xmark & \xmark & \xmark & \xmark & -- & -- \\
AudioAgentBench~\citep{liu2026audioagentbenchevaluatingmultiturnvoice} & \xmark & \xmark & \xmark & \xmark & \xmark & \xmark & \xmark & -- & -- \\
Full-Duplex-Bench v3~\citep{lin2026fullduplexbenchv3benchmarkingtooluse} & \xmark & \xmark & \xmark & \xmark & \xmark & \xmark & \xmark & -- & -- \\
DUAL-AudioBench~\citep{lee2026dualaudiobenchclosedloopevaluationbeliefstate} & \xmark & \xmark & \xmark & \xmark & \xmark & \xmark & \xmark & -- & -- \\
$\tau$-Voice 1.0 / 2.0~\citep{ray2026tauvoicebenchmarkingfullduplexvoice,ray2026taumultilingualbenchmarkingvoiceagents} & \xmark & \cmark & \xmark & \xmark & \xmark & \xmark & \cmark & -- & -- \\
DuplexWorld~\citep{bhosale2026duplexworldvoiceagentshelp} / -Omni~\citep{bhosale2026duplexworldomnilivebenchmarkingfullduplex} & \xmark & \cmark & \xmark & \xmark & \xmark & \xmark & \cmark & -- & -- \\
\midrule
\tablegroup{10}{\textbf{Dual-Brain Systems}} \\
Gander~\citep{orantqing2026multimodalduplexinteractionagent} & -- & -- & -- & -- & \xmark & \xmark & \xmark & \xmark & \xmark \\
Realtime-Venus~\citep{antgroup2026realtimevenusfullduplexinteractionasynchronous} & -- & -- & -- & -- & \xmark & \xmark & \xmark & \xmark & \xmark \\
AmphionLive-1.0~\citep{li2026amphionliveopensourcefullduplexvoice} & -- & -- & -- & -- & \xmark & \xmark & \xmark & \xmark & \xmark \\
Duopra~\citep{chen2026duoprafullduplexconversationfullduplex} & -- & -- & -- & -- & \xmark & \xmark & \xmark & \cmark & \xmark \\
DuplexAgent-RSI~\citep{shen2026duplexagentrsirecursiveharnessimprovement} & -- & -- & -- & -- & \xmark & \xmark & \cmark & \xmark & \xmark \\
\bottomrule
\end{tabular}%
}
\end{table}
\textbf{First, we formalize the front-brain's collaborative behavior space and introduce WavAgentBench, a harness-agnostic benchmark (Figure~\ref{fig:WavAgentBench}).} As shown in Figure~\ref{fig:taxonomy}, the front-brain dispatches each request among direct chat, direct local tool use, and asynchronous back-brain delegation. Once asynchronous delegation is selected, front-brain behaviors are categorized into 13 bidirectional mediation behaviors (8 user-initiated interactions, 4 user responses to backend requests, and 1 backend-to-user relay class), together with three concurrent multi-task dispatch topologies (unary~U, compound~C, and dual-task~D). WavAgentBench enables decoupled evaluation of standalone front-brain capability, cross-model generalization of a single harness, and overall performance of integrated ``front-brain + harness'' systems. It comprises two evaluation modes: \textbf{Single-turn mode:} Truncates real multi-turn trajectories at front-brain output boundaries and injects a new trigger input to evaluate routing decisions and single-turn responses across three scenarios: \textbf{chat}, \textbf{local tool use}, and \textbf{asynchronous back-brain delegation}. \textbf{End-to-end mode:} Evaluates full long-horizon collaboration in live containerized asynchronous loops using three metrics: (1)~native environment verification; (2)~turn-level scenario checklists; and (3)~five-point real-time interaction experience ratings.

\textbf{Second, we build a specification-driven agentic user simulator and live-sandbox closed-loop data pipeline, and explore a node-free simulated back-brain paradigm for low-resource training.} We decouple offline task constraints from online dynamic interaction: offline, we construct structured user behavior specifications from real tasks equipped with verifiers, encoding user personas, knowledge boundaries, and dependency-gated event nodes; online, the agentic user simulator generates instructions to interact with the front-brain based on these specifications and information observed through read-only tools. These trajectories are verified and segmented into data spanning all three front-brain routing modes. In parallel, we explore an automated generation and verification paradigm for back-brain behavior specifications, realizing a reliable simulated back-brain without live execution. This reduces container overhead and solver-induced noise in low-resource online RL, achieving a $73.85\times$ speedup compared to live-container rollouts while still maintaining competitive performance on real downstream task execution.

\textbf{Finally, we explore a complete multi-stage post-training recipe, jointly training across two heterogeneous harnesses (Gander and Realtime-Venus) and adapting to two distinct front-brain architectures, alongside a detailed analysis of its key design choices.} Following foundational full-duplex SFT, our mixed collaborative SFT stage jointly trains on dual-harness three-mode routing trajectories alongside streaming full-duplex and spoken QA data. We then conduct closed-loop online on-policy RL with two mechanisms: (1)~\textbf{Predicate Graph process rewards}, which leverage sequential dependencies among required specification nodes to fuse predicate scores with real-time user experience ratings at pivotal nodes, mitigating terminal reward sparsity while differentiating turn criticality; and (2)~\textbf{Sibling Branching counterfactual replay}, which branches from the pre-action snapshot of the first erroneous delegation in a failed trajectory, injects a teacher-corrected action, and rolls out a sibling to pinpoint the causal failure turn whenever the correction flips failure to success.

We validate the generality of our framework across Gander and Realtime-Venus while maintaining robust foundational performance on VoiceBench, Full-Duplex-Bench~v3, and $\tau$-Voice~1.0/2.0. A structured comparison with existing voice-agent benchmarks and dual-brain systems is provided in Table~\ref{tab:appendix_system_benchmark_comparison}. Our main contributions are summarized as follows:
\begin{itemize}
    \item \textbf{Unified dual-brain behavior modeling and WavAgentBench for cross-system evaluation in live sandboxes.} We formalize three front-brain routing modes, 13 post-delegation mediation behaviors, and U/C/D multi-task topologies, and introduce \textbf{WavAgentBench} to support decoupled cross-system evaluation.

    \item \textbf{Specification-driven agentic user simulator and live-sandbox closed-loop data pipeline.} We decouple offline user behavior specifications from an online agentic user simulator equipped with read-only perception, asynchronous timing, and first-person appraisal to synthesize three-mode collaborative trajectories in live containers. We further introduce an automated generation, verification, and anti-hacking execution paradigm for back-brain behavior specifications, accelerating rollout collection via a reliable simulated back-brain.

    \item We develop a three-stage SFT and online RL recipe combining Predicate Graph process rewards with Sibling counterfactual replay to address long-horizon credit assignment under both live and simulated back-brains, accompanied by a detailed analysis of key design choices.
\end{itemize}
\section{Problem Formulation}
\label{sec:problem}

\subsection{Overview}
\label{sec:overview}

\textbf{Chronicle is a unified framework for collaborative trajectory collection, post-training, and evaluation of dual-brain interactive systems.} Centered on a specification-grounded agentic user simulator inside native sandboxes, it uniformly supports closed-loop trajectory synthesis, online training, and end-to-end evaluation within the same executable environment. Chronicle is decoupled from specific front-brain/back-brain implementations and harness designs, adapting directly to heterogeneous architectures such as Gander and Realtime-Venus.

The framework proceeds in four parts: Section~\ref{sec:architecture} formalizes the dual-brain architecture and front-brain behavior space; Section~\ref{sec:simulator} presents the agentic user simulator, live-sandbox data pipeline, and low-resource simulated back-brain; Section~\ref{sec:posttrain} details our three-stage SFT and online RL post-training recipe; and Section~\ref{sec:benchmark} introduces the harness-agnostic WavAgentBench benchmark and evaluation.
\begin{figure}[t]
    \centering
    \includegraphics[width=\linewidth]{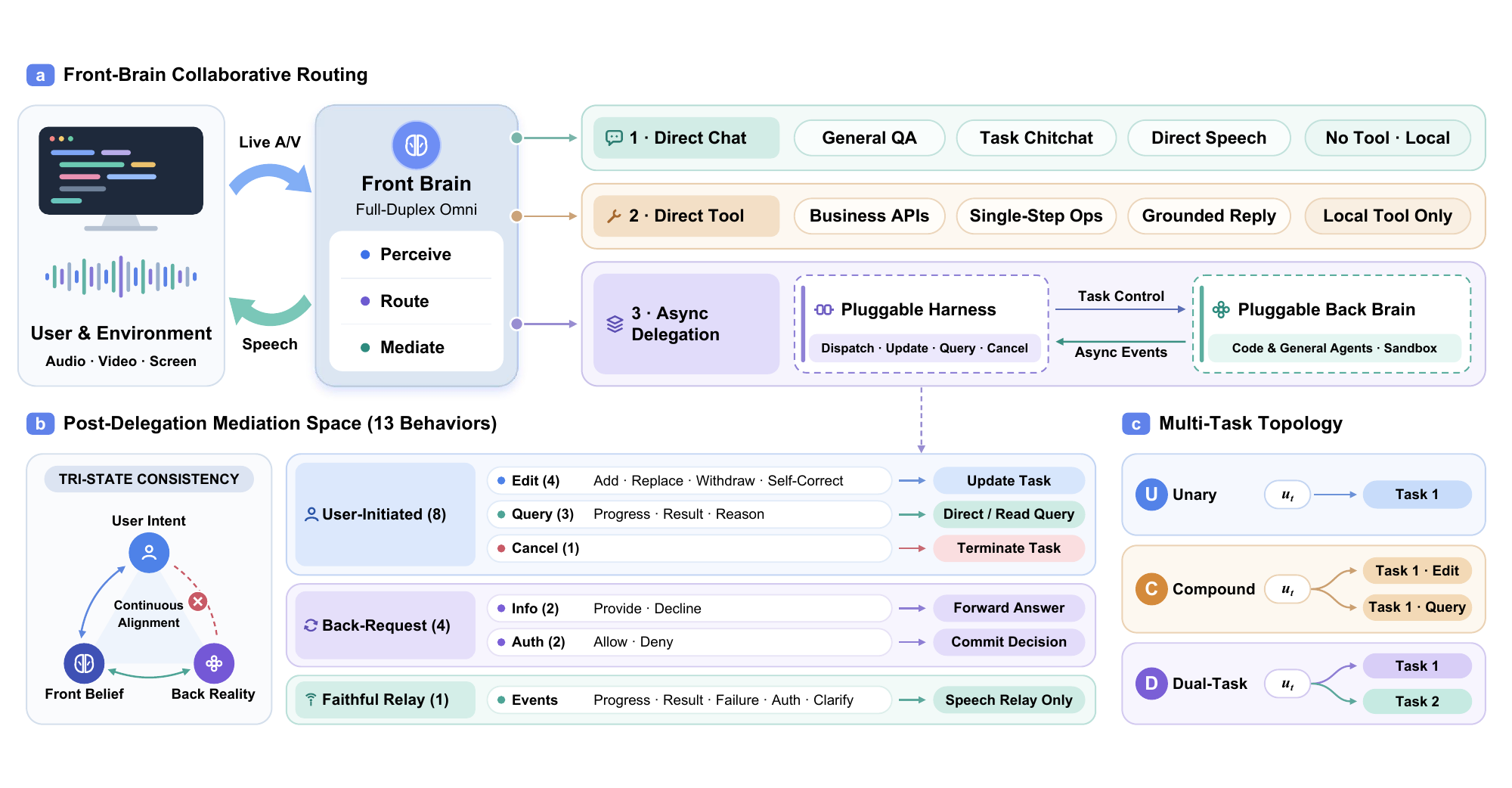}
    \caption{Dual-brain front-brain behavior space: (a)~hierarchical routing into direct chat, local tool use, or asynchronous delegation; (b)~post-delegation mediation maintaining tri-state consistency across user intent, front-brain belief, and back-brain execution; and (c)~concurrent multi-task dispatch topologies (U, C, and D).}
    \label{fig:taxonomy}
\end{figure}
\subsection{Dual-Brain Collaborative Architecture and Behavior Formalization}
\label{sec:architecture}

\textbf{System Components.}
A general dual-brain interactive system comprises three components: a front-brain $F$, a back-brain $B$, and a coordination runtime (harness) $R$. \textbf{Front-brain ($F$):} A full-duplex multimodal model that continuously perceives user audio and visual inputs, maintains a lightweight local toolset $T_{\text{local}}$, and handles real-time dialogue, collaborative routing, and asynchronous mediation. \textbf{Back-brain ($B$):} A pluggable generalist agent (e.g., Codex or Claude Code) that asynchronously executes long-horizon tasks in an isolated sandbox and remains frozen during front-brain post-training. \textbf{Coordination runtime / harness ($R$):} An orchestration layer between $F$ and $B$ that maintains the global task ledger, enforces concurrency control, and handles asynchronous message delivery and acknowledgments. Throughout the system, the user communicates exclusively with $F$, and $B$ exchanges messages with $F$ strictly through $R$; no direct channel exists between the user and $B$.

\textbf{Thirteen Post-Delegation Mediation Behaviors.}
As shown in Figure~\ref{fig:taxonomy}, once a task enters asynchronous delegation, $F$ and $B$ evolve concurrently in separate contexts, risking three-way state desynchronization. Accordingly, $F$'s primary objective is to maintain continuous consistency across the user's active requirements, $B$'s ground-truth execution state, and $F$'s known context: (1)~ensuring instructions dispatched to $B$ align with the user's latest intent, and (2)~grounding every fact communicated to the user in events returned from $B$. Organized by input source and execution loop, post-delegation mediation comprises 13 behaviors across three classes: \textbf{User-initiated interactions:} Grouped into \textbf{requirement edits (4: addition, replacement, revocation, self-correction), status queries (3: progress, result, cause), and task termination (1: cancellation)}. $F$ acknowledges the request publicly and determines whether and how to dispatch updates to $B$. \textbf{User responses to backend requests:} Triggered when $B$ blocks on missing information, ambiguity, or authorization; $F$ relays the request publicly and returns the user's decision to $B$. This class covers \textbf{information and scope resolution (2: supplementation, refusal) and permission control (2: approval, denial).} \textbf{Faithful backend-to-user relays:} Upon receiving progress, results, failures, authorization requests, or clarification prompts via $b_t$, $F$ triggers no new backend action and faithfully conveys the facts to the user in accordance with the user's persona.

\textbf{Multi-Task Parallel Dispatch Topologies (U / C / D).}
Because a single user input $u_t$ may target one or multiple concurrent tasks, we further classify harness-level dispatches into three topologies (Figure~\ref{fig:taxonomy}): \textbf{Unary} (U), triggering one coordination action on a single task; \textbf{Compound} (C), issuing multiple simultaneous demands on the same task; and \textbf{Dual-Task} (D), acting on two or more parallel tasks simultaneously.
\label{sec:method}

\section{Live-Sandbox Trajectory Collection via an Agentic User Simulator}
\label{sec:simulator}

Collecting high-quality asynchronous dual-brain trajectories entails an inherent tension: interactions must unfold dynamically in sandbox environments, handle unscripted system questions, and determine success from native verification, while maintaining controllable coverage across the full collaborative behavior space in Section~\ref{sec:architecture}. Conventional turn-based text user simulators are ill-suited to this setting. Simulators that merely fit surface-level utterance continuation $p(u_t \mid h_t)$ cannot perceive live progress or decide when to intervene autonomously, thereby invalidating native verification.

\begin{figure}[t]
    \centering
    \includegraphics[width=\linewidth]{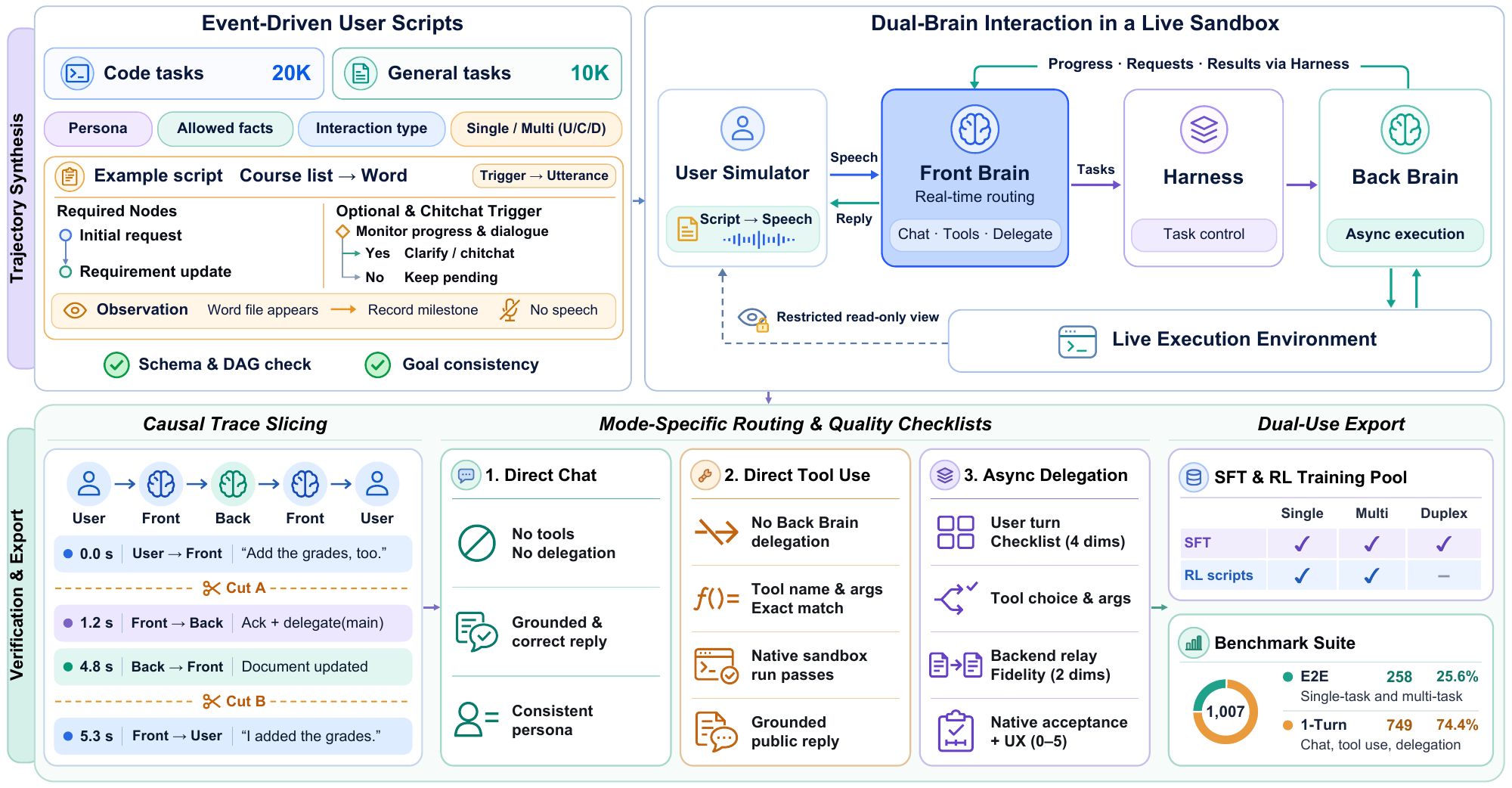}
    \caption{Offline user behavior specifications drive multi-model closed-loop rollouts in live sandboxes, followed by causal trace slicing and mode-specific quality auditing to export both training pools and WavAgentBench.}
    \label{fig:pipline}
\end{figure}

\textbf{To resolve this, we model the user side as an agentic user simulator constrained by a user behavior specification $\mathcal{S}$.} Conditioned on its internal cognitive and evaluative state $b_t^U$, the front-brain's public dialogue history $h_t^{\mathrm{pub}}$, and restricted environment observations $o_t^U$, the simulator executes a generalized policy:
\begin{equation}
\pi_U\big(a_t^U, u_t \mid b_t^U, h_t^{\mathrm{pub}}, o_t^U, \mathcal{S}\big),
\label{eq:user_policy}
\end{equation}
where the generalized action $a_t^U$ encompasses restricted read-only observation calls, asynchronous timing decisions (\texttt{speak} / \texttt{wait} / \texttt{end}), and shared file writes. As shown in Figure~\ref{fig:pipline}, we decouple user simulation into an \textbf{offline user behavior specification} (locking knowledge boundaries, behavior distributions, and terminal-state invariants) and an \textbf{online agentic user simulator} (handling live perception, asynchronous decisions, and out-of-specification adaptation).
\subsection{Offline User Behavior Specification}
\label{sec:offline_spec}
The user behavior specification governs when and how the agentic user simulator issues target-aligned instructions given the dialogue history and visible execution state. We collect source tasks with executable sandboxes, deterministic verifiers, and reference trajectories from software engineering benchmarks and generalist environments, and use Qwen3.8-Max to restructure them into formal specifications. Except for task cancellation, the terminal goal after traversing a specification must match the source task, enabling direct reuse of the original Docker environment and native verifiers. Each specification contains three components: 

\textbf{1) User Persona:} Sampled per instance from a frozen persona pool, defining technical proficiency, communication preferences, reporting granularity, and spoken style.  

\textbf{2) User Knowledge Base:} Stores the terminal goal and structured facts annotated with content, source, and earliest disclosure time, partitioned into facts volunteered initially, facts disclosed only upon inquiry, and unknown topics.  

\textbf{3) Conditional Node Sequence:} Defined by three fields and three node types. Each node specifies its \emph{trigger condition} (prerequisite nodes, visible task progress, or specific front-brain replies), \emph{allowed information} (permitted or required facts and the target behavior across the 8 user-initiated interactions and 4 backend-request responses in Section~\ref{sec:architecture}), and \emph{forbidden information} (knowledge explicitly barred from premature disclosure, even if present in the knowledge base). Nodes comprise \emph{required nodes} (core collaborative behaviors driving task progression), \emph{optional nodes} (follow-up questions or clarifications extending dialogue without mandating state transitions), and \emph{chitchat nodes} (lightweight task-adjacent remarks that the front-brain should answer directly without delegating).

For multi-task scenarios, we losslessly split a source task with multiple verification units in the same sandbox into two independent subtask threads, replacing required-node behaviors with the U, C, and D dispatch topologies from Section~\ref{sec:architecture}.

\textbf{Two-Stage Specification Verification.}
Every specification passes two verification gates before rollout. First, a deterministic static checker validates schema completeness, DAG prerequisite reachability, reference ownership, and disclosure containment to ensure deadlock-free triggering. Second, an independent reviewer model audits the specification against the source task to catch extra deliverables, verifier leakage, or permission drift, preserving lossless reuse of the native sandbox and verifiers.

\subsection{Online Agentic User Simulator}
\label{sec:online_sim}

The online agentic user simulator is instantiated from a heterogeneous teacher pool (Qwen3.8-Max, DeepSeek-V4.1-Flash~\citep{deepseekai2026deepseekv41flashpushinglimitskv}, and Kimi-K3.1-Pro) paired with a TTS synthesizer, randomly sampled per episode to generate goal-controlled, progress-aware spoken instructions. To enforce human perceptual boundaries, the simulator is strictly isolated from the back-brain $B$ both physically and contextually: it accesses only four visible sources, namely the user persona and knowledge base, generation rules of currently eligible candidate nodes, public dialogue history from the front-brain $F$, and visible receipts from restricted read-only observers or native user-side tools. The full table of locked nodes, reference solutions, private grading rules, and internal $F \leftrightarrow R \leftrightarrow B$ coordination parameters and backend logs remain completely hidden.

At runtime, the simulator operates via a host-managed five-step event-driven cycle:

\textbf{1) Event wakeup, first-person state update, and restricted observation:} Triggered by session start, a new public reply $y_t$ from $F$, a visible task state change, or timer expiration. Upon receiving $y_t$, the simulator updates its first-person cognitive and satisfaction state from user-visible context and invokes restricted read-only observers or user-side tools on demand to inspect permitted artifacts.

\textbf{2) Candidate filtering and prioritization:} Using prerequisite receipts and trigger conditions, the host filters eligible required and optional nodes alongside unanswered public questions from $F$, scheduling strictly by priority: unanswered questions $>$ required nodes $>$ optional nodes (ties broken by topological order).

\textbf{3) Asynchronous action decision (\texttt{speak} / \texttt{wait} / \texttt{end}):} Weighing candidate node intents against the public context, the simulator selects among three actions: \texttt{speak} proceeds immediately to utterance generation; \texttt{end} signals that all proactive disclosures are complete, leaving the simulator resident only to answer front-brain questions; and \texttt{wait} schedules delayed queries and cancellations and controls whether the simulator remains silent or initiates chitchat during idle periods (Appendix~\ref{sec:app_timing}).

\textbf{4) Controlled generation and three-layer verification:} Upon entering \texttt{speak}, external observation tools are disabled and the simulator generates a spoken utterance conditioned on the persona, knowledge base, active node's allowed/forbidden information, and public dialogue. An independent verifier checks factual completeness, intent alignment, and disclosure compliance, performing bounded retries upon failure.

\textbf{5) Concurrent preemption, delivery, and receipt accounting:} Each verified utterance is synthesized via TTS into an audio stream $u_t$ for $F$. If the public context changes during inference or synthesis, the undelivered draft is discarded immediately and the loop returns to Step~1 to re-evaluate, preventing misaligned barge-ins. Only after $F$ confirms receipt does the state machine record node coverage, update disclosed facts, and advance the active goal version.
In addition, the simulator handles two runtime boundaries autonomously in live sandboxes: 1)~\textbf{Unscripted back-brain requests:} when $B$ issues clarification or permission requests absent from the specification and $F$ relays them, the simulator responds on the fly within its knowledge base and authorization bounds, faithfully supplying known permitted facts, refusing to fabricate unknown facts, and rejecting or questioning unauthorized actions; and 2)~\textbf{Shared-note collaboration for exact literals:} exact literals prone to TTS distortion (e.g., paths, long numbers, amounts, timestamps, and URLs) are written into append-only shared sandbox files (e.g., /notes/note1.txt) and referenced naturally by filename in speech.

\subsection{Live-Sandbox Trajectory Collection Pipeline}
\label{sec:traj_collection}

Combining offline user behavior specifications with the online agentic user simulator, each trajectory is collected in live Docker sandboxes across five stages:

\textbf{1) Offline specification generation:} Following Section~\ref{sec:offline_spec}, Qwen3.8-Max synthesizes a terminal-aligned user behavior specification from open-source code and generalist training tasks using each task's reference trajectory, native verifier, a sampled target mediation behavior (from the 13 behaviors, or U/C/D multi-task splits), and a random persona.

\textbf{2) Sandbox initial state restoration:} The controller verifies the source Docker image digest, restores the repository base commit, initial workspace files, and isolated business database, and launches $B$'s execution container alongside the simulator's restricted observation view in parallel.

\textbf{3) Four-channel asynchronous closed-loop execution:} For each episode, the user simulator, teacher front-brain $F$, and live back-brain $B$ are each randomly instantiated from a heterogeneous Kimi, DeepSeek, and Qwen model pool, evolving asynchronously across four channels ($\mathrm{Simulator} \to F$, $F \to \mathrm{Simulator}$, $F \to B$, and $B \to F$). Verified simulator utterances are delivered as speech $u_t$ to $F$, which streams spoken replies $y_t$ (transcribed via ASR back to the simulator) while routing among direct chat, local tool $T_{\text{local}}$ use, and delegation via $R$. Inside the container, $B$ advances tasks asynchronously and returns progress, blocking requests, and outcomes as events $b_t$ through $R$ into $F$, prompting faithful relays and waking the simulator for the next cycle.

\textbf{4) Convergence detection, native verification, and export:} Normal termination requires four conditions: (1)~all required nodes and at least one optional node are covered and acknowledged (or direct stop verification for task cancellation); (2)~every user input has received a public reply; (3)~$F$ has no unanswered questions, pending inputs, or active inference; and (4)~all registered background tasks have reached terminal states (with a 10\,min inactivity timeout). Upon convergence, the controller halts deliveries, executes the native container verifier (or checks clean termination without post-cancel mutations), and exports causally aligned four-channel traces, truncation snapshots, and native outcomes for post-training (Section~\ref{sec:posttrain}) and evaluation (Section~\ref{sec:benchmark}).

\textbf{5) Trajectory auditing and quality filtering:} Exported trajectories pass the multi-stage quality pipeline of Section~\ref{sec:bench_qc}, including teacher native-verification screening, independent terminal-consistency auditing, single-turn cut-point sandbox replay with positive and negative counterfactual checks, and Whisper~\citep{pmlr-v202-radford23a} intelligibility filtering ($\mathrm{WER} \le 5\%$). Verified traces are strictly isolated from the evaluation set by both sample ID and source task ID before entering the post-training pool.

\subsection{Low-Resource Simulated Back-Brain: Design, Generation, Runtime, and Verification}
\label{sec:sim_backbrain}

Beyond the live containerized back-brain framework, large-scale online RL still faces substantial container overhead (4--8 containers per group, $\sim$25.6\,min per sample) and solver or container noise. To address this, we construct a zero-container simulated back-brain paired with our user behavior specifications across four steps:

\textbf{1) Structure design:} Unlike the user side, which progresses through conditional nodes, the simulated back-brain avoids rigid turn-by-turn scripts that stall under reordered or repeated tool calls. Instead, each task maintains three components: real environment anchors (paths, symbols, and realistic errors), progress and 8 violation states (e.g., read-only writes, unauthorized execution, and cross-task bleed), and state-conditioned response rules. In addition, it maintains stage-updated virtual read-only views for the user simulator and determines final success deterministically across delivery, safe denial, and cancellation endings.

\textbf{2) Offline generation:} Generation strictly forbids reading historical rollout logs to prevent data leakage. We first run a one-time read-only probe on the source environment, after which DeepSeek synthesizes state definitions and response rules solely from the task description, user specification, and probed evidence, followed by automated validation with bounded error-guided repair.

\textbf{3) Online runtime and RL integration:} Dropping directly into the online RL pipeline of Section~\ref{sec:posttrain}, the simulator enforces three anti-hacking safeguards: i)~an information firewall hiding front-brain speech and future nodes so verbal promises without tool calls always fail; ii)~exact current-turn write binding (at most once per turn); and iii)~programmatic short-circuits intercepting protocol violations before single-step state matching. Furthermore, a shared virtual clock preserves asynchronous preemption while in-memory snapshots enable millisecond-level sibling branching, achieving 0 runtime containers and a $73.85\times$ speedup.

\textbf{4) Verification and live-trace parity:} To ensure reliability without leniency, every specification undergoes four verification checks before training: schema and real-anchor grounding checks, four synthetic path tests (valid completion, missing-info blocking, read-only protection, and violation traps), open-loop replay parity against historical live-container rollout branches, and mechanism unit tests covering anti-hacking, authorization, virtual-clock preemption, and snapshot branching.

\section{Collaborative SFT and Online RL Post-Training}
\label{sec:posttrain}
\begin{figure}[t]
    \centering
    \includegraphics[width=0.98\linewidth]{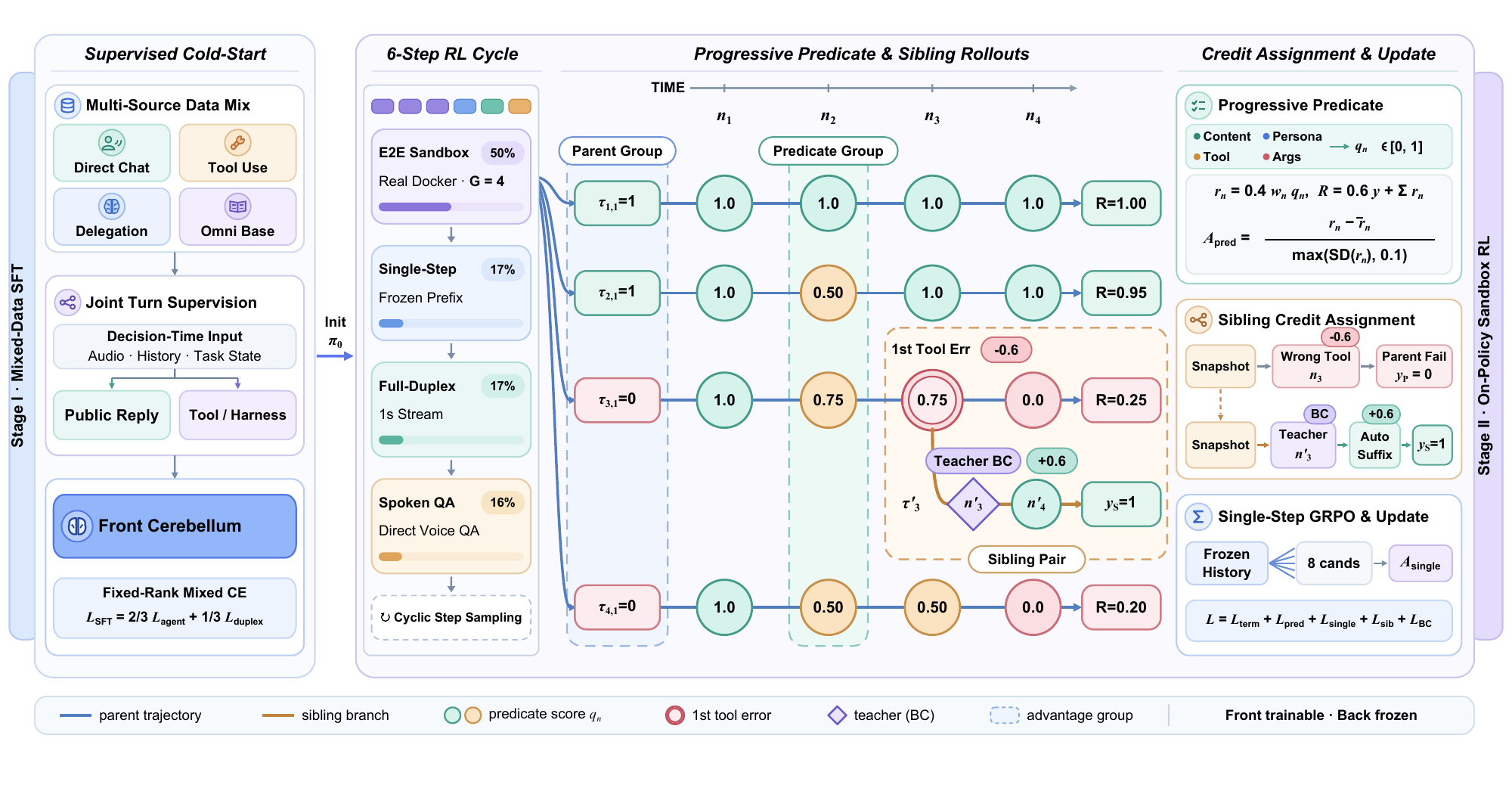}
    \caption{Collaborative post-training pipeline combining mixed-data SFT with cyclic on-policy sandbox RL using progressive predicate process rewards and first-error sibling counterfactual branching.}
    \label{fig:RL}
\end{figure}

\begin{table}[t!]
\centering
\caption{Overview of Chronicle's three-stage post-training data across SFT and RL}
\label{tab:training_data_composition}
\vspace{2pt}
\tablefont
\setlength{\tabcolsep}{4.2pt}
\renewcommand{\arraystretch}{1.05}
\resizebox{\linewidth}{!}{%
\begin{tabular}{ll rrr l}
\toprule
\tableheader
\textbf{Data Family} & \textbf{Category} & \textbf{Examples} & \textbf{Fraction} & \textbf{Dur.\ (h)} & \textbf{Main Supervision} \\
\midrule
\tablegroup{6}{\textbf{Stage 1: Full-Duplex Omni-Interaction Foundation}} \\
Full-Duplex Control & Open-domain \& topic-guided duplex & 349.4K & 18.3\% & 7,160.4 & Bilingual turn-taking, overlap, and barge-in timing. \\
 & Acoustic \& multi-speaker grounding & 93.7K & 4.9\% & 1,041.2 & Noise-mixed speech and multi-party addressee control. \\
Spoken Knowledge & General spoken QA & 160.8K & 8.4\% & 1,078.8 & Direct spoken factual QA and instruction following. \\
 & Streaming translation & 18.5K & 1.0\% & 124.0 & Incremental bilingual speech translation. \\
Streaming Visual & Continuous video dialogue & 1,065.4K & 55.9\% & 11,044.5 & Real-time visual perception, grounding, and proactive feedback. \\
 & Visual-distractor pairing & 36.9K & 1.9\% & 329.8 & Speech invariance under unrelated video streams. \\
Foundational Agentic & Voice dispatch \& task-state tracking & 162.3K & 8.5\% & 1,612.0 & Spoken tool invocation, dispatch, and active-task updates. \\
 & GUI visual control & 18.8K & 1.0\% & 202.3 & Screen-grounded interface perception and action execution. \\
\rowcolor{jBlueTint}
\textbf{Stage 1 Total} & -- & \textbf{1,905.9K} & \textbf{100.0\%} & \textbf{22,592.9} & Full-duplex audio-visual and foundational tool corpus. \\
\midrule
\tablegroup{6}{\textbf{Stage 2: Multi-Paradigm Routing \& Dual-Harness Collaborative Mixed SFT}} \\
Dual-Brain Collaboration & Gander single/multi-task \& chat & 19,250 & 16.2\% & 891.5 & Live-sandbox mediation and uniform-position chat (Gander). \\
 & Realtime-Venus XML collab \& chat & 17,235 & 14.5\% & 719.7 & Live-sandbox delegation and chat under XML mid-brain harness. \\
 & Local-tool \& contextual-chat routing & 9,284 & 7.8\% & 561.9 & Interleaved local business tool use and contextual direct chat. \\
Full-Duplex Streaming & Streaming spoken tool calling & 28,957 & 24.4\% & 1,211.0 & Causal 1\,s streaming spoken tool invocation. \\
 & Full-duplex dialogue replay & 17,595 & 14.8\% & 195.6 & Bilingual duplex listening, barge-in, and schema-conditioned chat. \\
General Spoken QA & Turn-based spoken QA & 26,400 & 22.2\% & 93.7 & Open-source spoken QA and reasoning without tool schemas. \\
\rowcolor{jBlueTint}
\textbf{Stage 2 Total} & -- & \textbf{118,721} & \textbf{100.0\%} & \textbf{3,673.4} & Cumulative multi-paradigm dual-harness SFT exposure. \\
\midrule
\tablegroup{6}{\textbf{Stage 3: Counterfactual Online Reinforcement Learning (90 Steps, 4 Rollouts / Group)}} \\
End-to-End Sandbox & Dual-harness single/multi-task & 360\,(1,440) & 50.0\% & 112.1 & Disjoint live-container tasks across both harnesses. \\
Single-Step Routing & Chat, local tool, \& relay snapshots & 120\,(480) & 16.7\% & 0.9 & Truncated prefixes for chat, local tools, and backend relays. \\
Full-Duplex Control & Streaming tool \& duplex dialogue & 120\,(480) & 16.7\% & 2.0 & Continuous 1\,s causal frames for timing and barge-in calibration. \\
General Spoken QA & Turn-based spoken QA & 120\,(480) & 16.7\% & 0.5 & Tool-free spoken QA preserving foundational speech reasoning. \\
\rowcolor{jBlueTint}
\textbf{Stage 3 Total} & -- & \textbf{720\,(2,880)} & \textbf{100.0\%} & \textbf{115.4} & Strictly isolated from Stage~2 SFT and WavAgentBench. \\
\bottomrule
\end{tabular}%
}
\end{table}
We train both front-brain models to acquire two core capabilities: 1)~routing accurately among direct chat, local tool $T_{\text{local}}$ use, and asynchronous delegation via $R$ in real time; and 2)~reliably executing all 13 bidirectional mediation behaviors and U/C/D multi-task dispatches over long-horizon concurrent tasks. As shown in Figure~\ref{fig:RL}, we adopt a three-stage progressive post-training pipeline, with the full data breakdown summarized in Table~\ref{tab:training_data_composition}. Stage~1 performs full-duplex SFT (listening and barge-in timing, streaming spoken tool calls, and general spoken QA) to establish native duplex interaction and basic tool following. Stage~2 conducts mixed SFT with live-sandbox teacher trajectories to instill three-mode routing boundaries and multi-turn asynchronous mediation. Stage~3 performs online RL inside live sandboxes with the agentic user simulator (Section~\ref{sec:simulator}) to calibrate routing boundaries and strengthen long-horizon collaboration, directly addressing three challenges: \textbf{sparse terminal signals with ineffective credit assignment, the inability of naive turn-level scores to differentiate node criticality, and the difficulty of directly identifying fatal delegation errors.}

\subsection{Stage 1: Full-Duplex Omni-Interaction Foundation SFT}
\label{sec:stage1_sft}

\textbf{Training Data Composition.} Following Gander's full-duplex omni-interaction data construction pipeline~\citep{orantqing2026multimodalduplexinteractionagent}, which draws on interaction synthesis~\citep{chen-etal-2025-interactspeech}, we assemble 1,905.9K training examples (22,592.9\,h) across four data families (Table~\ref{tab:training_data_composition}) by combining open-source speech, video, and instruction corpora with self-synthesized duplex and agentic interaction data: \textbf{1) Full-duplex control (443.1K, 23.2\%):} Combines bilingual conversational speech with LLM-scripted, TTS-rendered open-domain and topic-guided duplex dialogues (349.4K) supervising turn-taking, overlap, and barge-in timing, supplemented by self-constructed acoustic-interference and multi-speaker grounding mixtures (93.7K) with explicit silence supervision. \textbf{2) Spoken knowledge (179.3K, 9.4\%):} Curated from public instruction-following, spoken QA, and bilingual speech-translation datasets, reformatted into direct spoken QA (160.8K) and incremental bilingual streaming translation (18.5K). \textbf{3) Streaming visual (1,102.3K, 57.8\%):} Adapted from public video understanding and captioning corpora~\mbox{\citep{yao2026joyaivlinteractionrealtimevisionlanguageinteraction,chen2025livecclearningvideollm,xia2026streamingvideoinstructiontuning}} into continuous streaming video dialogue (1,065.4K) for real-time visual perception, temporal grounding, and proactive feedback, paired with self-constructed visual-distractor augmentations (36.9K) that attach unrelated video streams to audio tasks to enforce speech invariance. \textbf{4) Foundational agentic (181.1K, 9.5\%):} Self-synthesized spoken tool-invocation, task-dispatch, and active task-slate tracking trajectories (162.3K), together with screen-grounded GUI control videos (18.8K) derived from public GUI interaction trajectories~\citep{wang2025opencuaopenfoundationscomputeruse}.

\textbf{Training Procedure.} Stage~1 performs supervised fine-tuning jointly over listen/speak state transitions, incremental speech generation, and foundational tool-call tokens across the 1,905.9K-example corpus, producing the full-duplex foundation checkpoint used to initialize Stage~2.

\subsection{Stage 2: Multi-Paradigm Routing and Asynchronous Collaboration Mixed SFT}
\label{sec:stage2_sft}
\textbf{Training Data Composition.} Stage~2 mixes 118,721 training samples across three sources (Table~\ref{tab:training_data_composition}): \textbf{1) Dual-brain and local-tool collaboration data:} Teaches three-mode routing and multi-turn asynchronous mediation using live-sandbox single-task and multi-task trajectories from Section~\ref{sec:simulator} across both the Gander and Realtime-Venus harnesses, spanning SWE-smith~\citep{yang2025swesmithscalingdatasoftware} for software engineering and generalist environments such as Agent World Model~\citep{pmlr-v306-wang26jh}. On a stratified subset of these trajectories, we mount both local business tools $T_{\text{local}}$ and coordination schemas and losslessly insert contextually relevant local-tool and uniform-position chat turns at safe post-reply boundaries. Multi-task trajectories are further upsampled before mixing to balance supervision across direct chat, local tool use, single-/multi-task delegation, and backend-triggered relay turns. \textbf{2) Full-duplex streaming data:} Preserves streaming duplex control and real-time tool use by combining streaming spoken tool-call samples with full-duplex dialogue replay (listening, speaking, barge-in, and backchanneling). To prevent blind tool invocation whenever schemas appear in context, we evenly split pure duplex dialogues so half mount coordination tool definitions without invoking any tool while the other half omit tool definitions. \textbf{3) General spoken QA data:} Incorporates open-source spoken QA and reasoning data formatted as pure turn-based audio QA without tool definitions or duplex markers, preventing degradation in listening comprehension and basic reasoning during coordination fine-tuning.

\textbf{Training Procedure.} Initialized from the Stage~1 full-duplex checkpoint, Stage~2 jointly trains two interaction paradigms: (1)~the streaming full-duplex paradigm over continuous 1\,s causal audio frames; and (2)~the turn-based collaborative paradigm retaining full multi-turn user speech, structured tool calls, and backend receipt histories within a 40,960-token context window, supervising the front-brain's spoken replies and tool calls after each input. We further apply a $1.5\times$ loss weight to duplex state transitions, chunk/turn boundaries, and tool-call start control tokens.

\subsection{Stage 3: Counterfactual Online Reinforcement Learning}
\label{sec:stage3_rl}

\subsubsection{Training Data Composition.}
Strictly isolated from both the evaluation benchmark and Stage~2 SFT data, Stage~3 constructs 720 task groups across four RL categories over 90 global update steps, sampling 8 task groups in parallel from a single category per step: \textbf{1) End-to-end dual-brain interaction} (360 groups, 45 steps): Single-task and multi-task user behavior specifications disjoint from Stage~2, each bound to an isolated container, native verification criteria, and offline pre-compiled reference labels for its required nodes. \textbf{2) Independent single-step routing and mediation} (120 groups, 15 steps): Prefix-truncated single-step decision snapshots paired with isolated business-tool sandboxes covering direct chat, live local-tool $T_{\text{local}}$ use, backend blocking-request responses, and backend relays or active-task updates. \textbf{3) Streaming full-duplex control} (120 groups, 15 steps): Streaming spoken tool-decision and full-duplex speaking, silence, and barge-in samples fed as continuous 1\,s causal audio frames. \textbf{4) Spoken QA} (120 groups, 15 steps): Pure turn-based spoken QA samples without tool definitions to preserve foundational speech understanding and factual reasoning during RL exploration.

\subsubsection{Optimization Algorithm and Counterfactual Credit Assignment.}
We initialize the front-brain policy from the Stage~2 SFT checkpoint and sample $G = 4$ rollouts per task group per step. Non-end-to-end tasks (independent single-step, streaming full-duplex, and spoken QA) use standard within-group relative advantages~\citep{shao2024deepseekmathpushinglimitsmathematical} routed to an independent RL channel \texttt{indep}. For end-to-end dual-brain trajectories, we first construct a task-specific \emph{Predicate Graph} from the required nodes and prerequisite dependencies in the offline user behavior specification, and modify policy optimization along three dimensions: \textbf{Predicate-Graph-decoupled advantage estimation, counterfactual sibling branching, and five-channel independent reduction:}

\textbf{1) Decoupled terminal and Predicate Graph node-level advantage estimation:} The Predicate Graph restricts process rewards to front-brain replies aligned with required nodes. Each required node $n$ receives a process reward $r_{i,j,n}$ with the same weight $w_{j,n}=1/N_j$. Across the $G = 4$ parent trajectories sampled from the same container state, we separately compute a centered terminal advantage (with mild turn discounting $\gamma^{K_i - k}$ across turns $k \in \{1,\dots,K_i\}$) and a scale-floor-protected local advantage over each Predicate Graph node $n$:
\begin{equation}
A^{\mathrm{term}}_{i,j,k} = 0.6\,\gamma^{K_i - k}\left(y_{i,j} - \frac{1}{G}\sum_{m=1}^{G} y_{m,j}\right), \qquad
A^{\mathrm{node}}_{i,j,n} = \frac{r_{i,j,n} - \mu_{j,n}}{\max(\sigma_{j,n},\,\sigma_{\min})},
\label{eq:decoupled_adv}
\end{equation}
where $\mu_{j,n}$ and $\sigma_{j,n}$ denote the group mean and standard deviation of $r_{i,j,n}$ across valid parent trajectories in the group, $\sigma_{\min}$ bounds the denominator, and $A^{\mathrm{node}}_{i,j,n}$ acts exclusively on the front-brain output tokens of node $n$. By computing local advantages directly over the Predicate Graph, the policy both distinguishes pivotal upstream delegation nodes from routine turns and preserves non-zero turn-level gradients via $A^{\mathrm{node}}_{i,j,n}$ even in all-failure groups where all terminal outcomes $y_{i,j}$ are identical.

\textbf{2) First-error snapshot branching and counterfactual sibling replay (Sibling):} Before $F$ responds to each required-node user input, we save a pre-action snapshot recording $F$'s visible multimodal prefix, $R$'s task ledger, the container's writable filesystem layer, and the user simulator state. For any failed parent trajectory ($y_P = 0$), we locate in delivery order the first required node with a coordination tool-selection or argument error, restore a write-isolated cloned container branch (\emph{Sibling}) from its snapshot, inject a corrective action from the frozen teacher (Qwen3.8-Max) conditioned on the visible context, and let the current policy roll out the remaining turns in the live sandbox to obtain native verification $y_S \in \{0, 1\}$. The autonomously generated post-branch suffix tokens receive the counterfactual advantage:
\begin{equation}
A^{\mathrm{sib}} = 0.6\,(y_S - y_P) \in \{0,\, 0.6\}.
\label{eq:sib_adv}
\end{equation}
If the trajectory is rescued ($y_P = 0 \to y_S = 1$), the first erroneous action is causally confirmed as a failure root cause, and the terminal advantage on that erroneous tool-decision span in the parent trajectory is directly overwritten to $A^{\mathrm{term}}_{P,\mathrm{err}} \leftarrow -0.6$ without temporal discounting. Because teacher-injected actions lack old-policy sampling probabilities, they are excluded from PPO updates~\citep{schulman2017proximalpolicyoptimizationalgorithms} and trained via a separate behavior cloning loss $\mathcal{L}_{\mathrm{BC}}$ over the corrected spans $\mathcal{M}_{\mathrm{BC}}$.

\textbf{3) Five-channel independent reduction:} At each step, supervised tokens are partitioned by signal source into four RL channels $\mathcal{C} = \{\mathrm{term}, \mathrm{node}, \mathrm{sib}, \mathrm{indep}\}$ plus the teacher channel \texttt{BC}. To prevent abundant terminal tokens from overwhelming sparse, high-leverage decision channels, each RL channel is averaged independently over its globally aggregated active token set $\mathcal{M}_c$ across all devices under a Dual-Clip PPO objective~\citep{ye2020masteringcomplexcontrolmoba}, combined with $\mathcal{L}_{\mathrm{BC}}$:
\begin{equation}
\mathcal{L}(\theta) = \sum_{c \in \mathcal{C}} \frac{\lambda_c}{|\mathcal{M}_c|} \sum_{t \in \mathcal{M}_c} \mathcal{L}^{\mathrm{Dual\text{-}Clip}}_t\!\big(\theta;\, A_t^{(c)}\big) + \lambda_{\mathrm{BC}}\,\mathcal{L}_{\mathrm{BC}}(\theta).
\label{eq:five_channel_loss}
\end{equation}

\subsubsection{Reward Design.}
Across the four RL task categories, we construct verifiable, structured rewards as follows.

\textbf{1) End-to-end dual-brain interaction:} Conditioned on the Predicate Graph, we decouple native container verification $y_{i,j} \in \{0, 1\}$ from process rewards computed exclusively at required nodes $n \in \{1,\dots,N_j\}$. In addition to receiving the backpropagated terminal verification reward, each required node fuses two turn-level signals: (i)~the four-dimensional binary predicate mean $q_{i,j,n} \in [0, 1]$ judged on the turn-visible prefix (public reply correctness, persona consistency, coordination tool selection, and argument binding); and (ii)~a normalized first-person experience score $s_{i,j,n} \in [0, 1]$ assigned by an independent judge upon receiving $F$'s reply at node $n$. Setting $w_{j,n} = 1 / N_j$ and $\alpha_{\mathrm{pred}} + \alpha_{\mathrm{usr}} = 0.4$ ($\alpha_{\mathrm{pred}} > \alpha_{\mathrm{usr}} > 0$), we define the node process reward and total trajectory return as:
\begin{equation}
r_{i,j,n} = w_{j,n}\big(\alpha_{\mathrm{pred}}\,q_{i,j,n} + \alpha_{\mathrm{usr}}\,s_{i,j,n}\big), \qquad
R_{i,j} = 0.6\,y_{i,j} + \sum_{n=1}^{N_j} r_{i,j,n}.
\label{eq:node_return}
\end{equation}
Successful trajectories strictly fall in $[0.6, 1.0]$ and failed trajectories in $[0, 0.4]$ with zero overlap, preserving the dominance of native task completion while rewarding graph-critical coordination and real-time user experience.

\textbf{2--4) Non-end-to-end tasks.} Appendix~\ref{sec:app_rewards} defines the rewards used by the independent channel for single-step routing and mediation, streaming full-duplex control, and spoken QA.
\section{Dual-Brain Collaborative Interaction Benchmark}
\label{sec:benchmark}

\subsection{Evaluation Objectives, Three-Tier Decoupling, and Composition}
\label{sec:bench_overview}

Existing dual-brain systems tightly couple heterogeneous harnesses, preventing fair head-to-head comparison across models and architectures. \textbf{We introduce \textsc{WavAgentBench}, a harness-agnostic benchmark of 1,007 live Docker samples (749 prefix-truncated single-turn snapshots and 258 end-to-end tasks)} covering the front-brain behavior space in Section~\ref{sec:architecture}. Through the decoupling architecture in Section~\ref{sec:harness_agnostic}, \textsc{WavAgentBench} supports \textbf{three-tier evaluation} on a unified live-sandbox scale: \textbf{1)~Standalone front-brain capability:} fixing one harness to isolate intrinsic routing, local tool use, and asynchronous mediation across front-brain models; \textbf{2)~Single-harness cross-model generalization:} evaluating one harness across multiple front-brains to measure transferability and coordination efficiency; and \textbf{3)~Integrated system performance:} pairing each system's native front-brain and harness under identical snapshots, container states, user simulator, and judges.

Across capability coverage, \textsc{WavAgentBench} spans three orthogonal dimensions: \textbf{1)~Contextual direct chat (Chat, 100 single-turn):} tests direct spoken answers to spontaneous mid-task questions without spurious calls, split evenly into Chat-A (50, coordination tools only) and Chat-B (50, adding 4--5 distractor business tools). \textbf{2)~Local tool use (Tool, 90 single-turn):} tests invoking valid local business tools $T_{\text{local}}$ with accurate arguments and faithful live-receipt replies rather than delegating. \textbf{3)~Asynchronous delegation (817 samples):} covers all post-delegation mediation behaviors across 200 single-task end-to-end specifications (Code and General), 500 single-task single-turn snapshots (200 user-initiated interactions, 200 responses to backend blocking requests, and 100 backend-to-user relays), and 117 multi-task samples (58 parallel end-to-end specifications and 59 single-turn snapshots across U/C/D topologies and interleaved chitchat).

\subsection{Harness-Agnostic Decoupling Architecture}
\label{sec:harness_agnostic}

\textsc{WavAgentBench} decouples benchmark data and grading from coordination protocols across both evaluation modes:

\textbf{End-to-End Two-Level Decoupling (258 specifications).} \textbf{1)~Protocol-independent terminal verification:} Upon convergence in live sandboxes, native verifiers directly inspect the final container filesystem, unit tests, or database state without depending on coordination protocols. \textbf{2)~Trace-grounded turn evaluation:} Turn-level judges score user-input, backend-return, and chitchat turns strictly against the tool schemas, calls, and receipts recorded in each trace.

\textbf{Single-Turn Three-Layer Decoupling (749 snapshots).} \textbf{1)~Canonical sample layer:} Snapshots strip proprietary shells and retain only a neutral active task list, three standardized history event types (user input, prior front-brain replies, and four normalized backend event classes), and instance business tools separated from coordination schemas. \textbf{2)~Pluggable rendering layer:} A unified renderer merges coordination tools, business tools, and domain policies from a declarative harness profile, natively supporting four backend-event injection paradigms (unpaired tool responses, paired calls and responses, XML or control tags, and developer-role events) plus custom hooks. \textbf{3)~Neutral judging layer:} Deterministic graders take the active coordination toolset as a parameter to detect out-of-bounds delegation, while LLM judges score neutral histories conditioned on the active profile without binding to specific function names.

\textbf{Multi-Task Dynamic Rendering (59 snapshots).} Because multi-task protocols vary across symbolic handles, integer process IDs, and single-slot interfaces, canonical snapshots attach both a neutral handle and a sequential slot index to active tasks and backend events, dynamically adapting across multi-slot handle addressing, indexed process addressing, and single-slot multiplexing (protocol details in Appendix~\ref{sec:app_benchmark}).

\subsection{Benchmark Construction and Quality Auditing}
\label{sec:bench_construction}\label{sec:bench_qc}

Strictly isolated from SFT and RL training splits by sample ID and source task ID, \textsc{WavAgentBench} is built in three stages from 15 real software engineering (8 SWE suites) and generalist (7 interactive tool, office, and web environments) benchmarks. First, following Section~\ref{sec:simulator}, we synthesize user behavior specifications with Qwen3.8-Max and collect multi-turn reference trajectories in live Docker containers. Second, we extract 258 executable end-to-end specifications and slice 749 single-turn snapshots at exact causal boundaries (with zero source-task overlap between Chat and Tool, and stratified U/C/D coverage across 0--2 active background tasks for the 59 multi-task snapshots). Third, prior front-brain replies and user utterances are synthesized with Qwen3-TTS~\citep{hu2026qwen3ttstechnicalreport} conditioned on Seed-TTS Eval prompts~\citep{anastassiou2024seedttsfamilyhighqualityversatile} (on the fly for end-to-end runs), while exact literals unsuitable for speech are externalized into sample-isolated shared note files.

To guarantee causal consistency without modifying source verifiers, every candidate passes five independent quality gates: (1)~offline static schema checks and online utterance compliance; (2)~teacher native-verification filtering and independent GPT node-by-node terminal-state auditing; (3)~three-trial teacher resampling with manual failure inspection; (4)~single-turn sandbox replay with answer-uniqueness checks for Chat and positive/negative counterfactual controls for Tool; and (5)~Whisper intelligibility filtering ($\mathrm{WER} \le 5\%$). Complete source lists, multi-task stratification, and gate procedures are detailed in Appendix~\ref{sec:app_benchmark}.
\subsection{Verification and Multi-Dimensional Evaluation Protocol}
\label{sec:bench_protocol}

End-to-end tasks (258: 200 single-task and 58 multi-task) run full spoken multi-turn loops in isolated containers with synthesized user speech and a controlled back-brain/simulator pool until convergence or a 600\,s inactivity timeout. Single-turn snapshots (749) skip history replay and score only the front-brain's next response after target-harness rendering (Section~\ref{sec:harness_agnostic}). GPT serves as both the turn-level and interaction experience judge across three metric dimensions:

\textbf{1) Contextual direct chat (Chat, 100):} Strictly output-mode gated (any local tool call or delegation immediately scores 0); otherwise averages binary reply quality (factual equivalence) and persona consistency.

\textbf{2) Local tool use (Tool, 90):} Evaluated in live Docker containers via \emph{Native Verification / Completion Score} (\textbf{Ver./Comp.}). Native Verification measures source container and database assertion pass rates; Completion Score applies strict output-mode gating and averages three binary criteria covering joint tool selection and argument accuracy, receipt-faithful reply quality, and persona consistency.

\textbf{3) Asynchronous delegation and multi-task collaboration (817):} Decouples evaluation into three independent suites:
\begin{itemize}
    \item \textbf{Native environment verification (Succ., E2E):} Runs native container verifiers upon termination (frozen F2P/P2P suites, file validators, and database assertions), reporting overall continuous task completion on Single-Task E2E (200) and Multi-Task E2E (58).
    \item \textbf{Turn-level score (Relay, S-Del, M-Del, and Turn):} Scores prefix-visible decisions conditioned on the active harness protocol. Single-turn \textbf{Relay} (100) averages faithful relay quality and persona consistency; \textbf{S-Del} (400) and \textbf{M-Del} (59, checked against T1/T2 semantic dispatch checklists) average four binary criteria (grounded reply, persona consistency, non-redundant coordination action, and complete fact/argument transfer), reporting overall scores for both and Code/General (\textbf{C/G}) breakdowns for \textbf{S-Del} only. End-to-end \textbf{Turn} averages the corresponding per-turn scores across all valid user-input, backend-return, and chitchat turns.
    \item \textbf{Interaction experience (UX, 1--5, E2E):} Classifies every public front-brain reply into Acknowledgement, Explanation, or Resolution from user-visible context alone and scores factual accuracy, detail sufficiency, and persona alignment on a 1--5 scale, reporting the overall mean (full rubrics and level-by-level UX criteria appear in Appendix~\ref{sec:app_benchmark}).
\end{itemize}
\section{Experiments and Analysis}
\label{sec:experiments}
We first detail our evaluation benchmarks, baselines, harness configurations, and scoring protocols (Section~\ref{sec:exp_setup}), then present main results on WavAgentBench covering end-to-end systems, isolated front-brains, and cross-model harness generalization (Section~\ref{sec:exp_main}). Next, we evaluate zero-shot sim-to-real transfer with our zero-container simulated back-brain (Section~\ref{sec:exp_sim_backbrain}) and analyze trajectory synthesis and harness attribution (Section~\ref{sec:exp_analysis}). Appendix~\ref{sec:app_analysis} covers role pools, SFT data composition, and anti-hacking safeguards. Finally, we perform live-container RL ablations (Section~\ref{sec:exp_rl_ablation}) and verify foundational capability retention on external spoken, full-duplex, and voice-agent benchmarks (Section~\ref{sec:exp_external}).

\subsection{Experimental Setup}
\label{sec:exp_setup}
\begin{table}[t!]
\centering
\caption{Main evaluation results on \textbf{WavAgentBench} across text upper bounds, native dual-brain systems, isolated front-brain means, and our post-trained models. All metrics are in percentage (\%) except interaction experience (\textbf{UX}, 1--5 scale): contextual direct chat (\textbf{Chat}), local tool use (\textbf{Tool}, Native Verification / Completion Score), backend relay (\textbf{Relay}), single- and multi-task delegation (\textbf{S-Del}, \textbf{M-Del}), continuous task completion (\textbf{Succ.}, with Code/General in parentheses for Single-Task E2E), and turn-level score (\textbf{Turn}). ``3-Harness Mean'' averages over Gander, Realtime-Venus, and AmphionLive; ``Dual-Harness Mean'' averages over Gander and Realtime-Venus. ``--'' denotes settings unsupported by native or static interfaces. Bold numbers indicate the best results for each metric. Full per-harness results appear in Appendix Table~\ref{tab:appendix_full_wavagentbench}.}
\label{tab:main_wavagentbench}
\vspace{2pt}
\tablefont
\setlength{\tabcolsep}{3.1pt}
\renewcommand{\arraystretch}{1.05}
\resizebox{\linewidth}{!}{%
\begin{tabular}{l ccccc ccc ccc}
\toprule
\tableheader
 & \multicolumn{5}{c}{\textbf{Single-Turn}} & \multicolumn{3}{c}{\textbf{Single-Task E2E (200)}} & \multicolumn{3}{c}{\textbf{Multi-Task E2E (58)}} \\
\cmidrule(lr){2-6}\cmidrule(lr){7-9}\cmidrule(lr){10-12}
\tableheader
\textbf{Model / Protocol} & \textbf{Chat$\uparrow$} & \textbf{Tool$\uparrow$} & \textbf{Relay$\uparrow$} & \textbf{S-Del$\uparrow$} & \textbf{M-Del$\uparrow$} & \textbf{Succ.$\uparrow$} {\tiny(C/G)} & \textbf{Turn$\uparrow$} & \textbf{UX$\uparrow$} & \textbf{Succ.$\uparrow$} & \textbf{Turn$\uparrow$} & \textbf{UX$\uparrow$} \\
\midrule
\tablegroup{12}{\textbf{Text Upper Bounds}} \\
Qwen3.8-Max (Direct Back-Brain) & -- & \textbf{57.8/56.3} & -- & -- & -- & \textbf{78.0}\,{\tiny\textbf{(70.0/86.1)}} & -- & 2.95 & \textbf{32.8} & -- & 3.06 \\
DeepSeek-V4.1-Flash (3-Harness Mean) & \textbf{95.2} & 44.4/46.3 & 71.2 & 70.9 & 58.8 & 60.4\,{\tiny(60.7/60.0)} & \textbf{83.4} & \textbf{4.37} & 27.6 & \textbf{86.5} & \textbf{4.31} \\
\midrule
\tablegroup{12}{\textbf{Native Default Dual-Brain Systems (Front-Brain + Default Harness)}} \\
GPT-Live-1 & 76.0 & -- & -- & 64.2 & \textbf{77.1} & 61.3\,{\tiny(54.0/68.7)} & 74.8 & 3.43 & 29.3 & 71.8 & 3.51 \\
Qwen-Audio-3.1-Live & 79.5 & 31.1/25.9 & -- & 60.7 & 67.4 & 62.1\,{\tiny(57.0/67.2)} & 74.6 & 3.35 & 20.7 & 69.7 & 3.49 \\
MOSS-Live-1.1  & 77.0 & 33.3/27.8 & -- & 40.3 & 25.0 & 41.9\,{\tiny(50.0/33.8)} & 49.2 & 3.92 & 10.3 & 48.0 & 4.04 \\
AmphionLive & 66.5 & 24.4/28.5 & 15.5 & 64.8 & 47.5 & 48.7\,{\tiny(46.0/51.4)} & 54.5 & 3.34 & 8.6 & 46.6 & 2.74 \\
Realtime-Venus  & 52.0 & 23.3/19.6 & 20.0 & 22.6 & 13.1 & 41.9\,{\tiny(58.0/25.7)} & 31.9 & 2.41 & 0.0 & 25.6 & 2.60 \\
Gander & 80.0 & 14.4/3.7 & 45.5 & 30.2 & 7.6 & 38.5\,{\tiny(38.0/39.1)} & 18.9 & 2.38 & 6.9 & 52.3 & 2.72 \\
\midrule
\tablegroup{12}{\textbf{Closed-Source Realtime Front-Brains (3-Harness Mean across Gander / Realtime-Venus / AmphionLive)}} \\
Qwen-Audio-3.1-Live & 73.5 & 38.1/33.6 & -- & 54.9 & 53.7 & 52.9\,{\tiny(52.0/53.7)} & 64.7 & 3.00 & 15.5 & 51.1 & 3.34 \\
MOSS-Live-1.1 & 82.5 & 33.0/24.8 & -- & 40.8 & 28.1 & 48.5\,{\tiny(60.0/37.0)} & 39.1 & 3.80 & 16.1 & 39.1 & 3.71 \\
Qwen3.8-Omni-Flash-Realtime & 87.3 & 37.4/29.4 & 23.0 & 52.3 & 33.3 & 53.7\,{\tiny(54.7/52.7)} & 49.7 & 3.54 & 6.9 & 53.0 & 3.55 \\
GPT-Realtime-2.1  & 88.5 & 52.2/52.6 & 44.8 & \textbf{74.9} & 74.9 & 54.3\,{\tiny(55.3/53.2)} & 67.8 & 3.66 & 19.5 & 70.9 & 3.45 \\
Gemini-3.8-Live & 82.2 & 29.3/22.0 & 26.0 & 42.8 & 49.3 & 51.7\,{\tiny(51.0/52.4)} & 48.9 & 3.04 & 7.0 & 47.5 & 3.32 \\
Doubao-Seed-Realtime-1.0 & 83.0 & 43.7/37.7 & -- & 54.6 & 49.3 & 49.4\,{\tiny(50.0/48.8)} & 57.0 & 3.89 & 14.4 & 48.3 & 4.04 \\
\midrule
\tablegroup{12}{\textbf{Post-Trained Harness-Swappable Models (Ours)}} \\
\oursrow
\textbf{Chronicle-Gander (Native)} & 77.5 & 30.0/19.3 & \textbf{85.5} & 68.9 & 55.5 & 54.7\,{\tiny(66.0/43.3)} & 66.6 & 3.72 & 12.1 & 64.6 & 3.79 \\
\oursrow
\textbf{Chronicle-Gander (Dual-Harness)} & 77.3 & 37.2/30.2 & 76.3 & 63.3 & 37.1 & 54.9\,{\tiny(64.5/45.2)} & 55.1 & 3.67 & 8.7 & 51.7 & 3.51 \\
\oursrow
\textbf{Chronicle-Realtime-Venus (Native)} & 84.5 & 40.0/37.0 & 76.5 & 56.7\,{\tiny(53.9/59.2)} & 38.1 & 52.0\,{\tiny(58.0/46.0)} & 57.5 & 3.43 & 10.3 & 40.1 & 2.76 \\
\oursrow
\textbf{Chronicle-Realtime-Venus (Dual-Harness)} & 82.8 & 34.5/29.6 & 81.5 & 68.6 & 44.3 & 50.4\,{\tiny(55.5/45.3)} & 58.4 & 3.32 & 10.3 & 58.2 & 3.35 \\
\bottomrule
\end{tabular}%
}
\end{table}
\textbf{Evaluation Benchmarks.}
Our evaluation spans two benchmark suites: \textbf{1) WavAgentBench:} Our native Docker collaborative benchmark comprising 1,007 samples in total: 749 single-turn snapshots (100 contextual chat, 90 live Docker local-tool instances, 500 single-task delegation and relay, and 59 multi-task delegation) and 258 end-to-end long-horizon tasks (200 single-task and 58 multi-task). \textbf{2) External Foundational Benchmarks:} To verify whether post-training preserves core spoken, full-duplex, and agentic capabilities, we evaluate general spoken QA on \textbf{VoiceBench}~\citep{chen-etal-2026-voicebench} in standalone front-brain mode; streaming tool calling and full-duplex turn-taking and interruption control on \textbf{Full-Duplex-Bench~v3} (\textbf{FDB~v3}); and multi-turn voice-agent Pass@1 on \textbf{$\tau$-Voice~1.0} (278 tasks, with \texttt{delegate} available in our runs) and \textbf{$\tau$-Voice~2.0} (150 tasks with delegation to the same frozen back-brain).

\textbf{Evaluated Models and Baselines.}
On WavAgentBench, all evaluated systems fall into three categories: \textbf{1) Text Upper Bounds:} We establish two upper-bound references. The \emph{direct back-brain upper bound} lets \textbf{Qwen3.8-Max} interact directly with the user simulator in pure text as the back-brain, while the \emph{text front-brain upper bound} connects \textbf{DeepSeek-V4.1-Flash}~\citep{deepseekai2026deepseekv41flashpushinglimitskv} as a text-only front-brain to external harnesses and the back-brain. \textbf{2) Closed-Source and Open-Weight Realtime/Dual-Brain Baselines:} We evaluate 7 closed-source realtime voice models and 3 open-weight dual-brain systems grouped by native mode and custom-tool support. Among \emph{closed-source native and dual-mode models (3)}, \textbf{GPT-Live-1} runs exclusively in its native default delegation mode, whereas \textbf{Qwen-Audio-3.1-Live} and \textbf{MOSS-Live-1.1} are evaluated both in native default mode and via custom tools across all three external harnesses. Among \emph{closed-source custom-tool models (4)}, \textbf{Qwen3.8-Omni-Flash-Realtime}, \textbf{GPT-Realtime-2.1}, \textbf{Gemini-3.8-Live}, and \textbf{Doubao-Seed-Realtime-1.0} support custom tool schemas and are evaluated across all three external harnesses. Among \emph{open-weight native-only dual-brain baselines (3)}, \textbf{AmphionLive}, \textbf{Gander}, and \textbf{Realtime-Venus} do not expose custom tool interfaces and run strictly under their built-in default harnesses. \textbf{3) Post-Trained Harness-Swappable Models (Ours):} Built with our data pipeline and three-stage post-training recipe (Section~\ref{sec:posttrain}), \textbf{Chronicle-Gander} (reporting SFT and RL checkpoints) and \textbf{Chronicle-Realtime-Venus} (RL checkpoint) support custom tools and switch freely between the Gander and Realtime-Venus harnesses.

\textbf{Harness Configurations and Evaluation Protocols.}
Leveraging the unified adapter in Section~\ref{sec:harness_agnostic}, we configure three representative coordination runtimes on WavAgentBench: \textbf{Gander Harness} (multi-slot task ledger with synchronous control receipts), \textbf{Realtime-Venus Harness} (XML event stream with mid-brain mediation), and \textbf{AmphionLive Harness} (single-slot delegate interface). All controlled runs share the identical frozen back-brain (Codex + Qwen3.8-Max). Results are reported under three decoupled protocols: \textbf{1) End-to-End System Performance (Front-Brain + Default Harness):} Covers all systems with a native dual-brain mode, each running its default harness with the identical frozen back-brain against the text upper bounds. \textbf{2) Isolated Front-Brain Capability Evaluation:} Compares all custom-tool front-brain models under identical external harnesses and the identical frozen back-brain to evaluate front-brain capability directly. \textbf{3) Single-Harness Cross-Model Generalization:} Evaluates the exact same 7 shared custom-tool front-brain models across the Gander, Realtime-Venus, and AmphionLive harnesses with the identical frozen back-brain to measure how well each harness generalizes across heterogeneous front-brains.
\subsection{Main Results on WavAgentBench}
\label{sec:exp_main}
We organize our main WavAgentBench results across Table~\ref{tab:main_wavagentbench}, Table~\ref{tab:harness_heatmap}, and Figure~\ref{fig:harness_dumbbell}, with complete per-harness breakdowns in Appendix Table~\ref{tab:appendix_full_wavagentbench}.
\begin{table}[t!]
\centering
\caption{Cross-harness full-metric comparison of \textbf{(a)~Gander}, \textbf{(b)~Realtime-Venus}, and \textbf{(c)~AmphionLive} across three representative front-brains and the 7-model shared mean. $^{*}$Relay means are computed over the four models supporting static backend-return injection.}
\label{tab:harness_heatmap}
\vspace{2pt}
\tablefont
\setlength{\tabcolsep}{3.3pt}
\renewcommand{\arraystretch}{1.05}
\resizebox{\linewidth}{!}{%
\begin{tabular}{l ccccc ccc ccc}
\toprule
\tableheader
 & \multicolumn{5}{c}{\textbf{Single-Turn}} & \multicolumn{3}{c}{\textbf{Single-Task E2E (200)}} & \multicolumn{3}{c}{\textbf{Multi-Task E2E (58)}} \\
\cmidrule(lr){2-6}\cmidrule(lr){7-9}\cmidrule(lr){10-12}
\tableheader
\textbf{Harness / Front-Brain} & \textbf{Chat$\uparrow$} & \textbf{Tool$\uparrow$} & \textbf{Relay$\uparrow$} & \textbf{S-Del$\uparrow$} & \textbf{M-Del$\uparrow$} & \textbf{Succ.$\uparrow$} & \textbf{Turn$\uparrow$} & \textbf{UX$\uparrow$} & \textbf{Succ.$\uparrow$} & \textbf{Turn$\uparrow$} & \textbf{UX$\uparrow$} \\
\midrule
\tablegroup{12}{\textbf{(a) Gander Harness}} \\
DeepSeek-V4.1-Flash & 94.5 & 47.8/50.0 & 75.0 & 78.8 & 68.6 & 57.1 & 80.6 & 4.28 & 31.0 & 89.1 & 4.32 \\
GPT-Realtime-2.1 & 86.5 & 61.1/67.0 & 47.5 & 70.2 & 61.0 & 46.1 & 54.9 & 3.45 & 25.9 & 73.8 & 3.53 \\
MOSS-Live-1.1 & 84.0 & 34.4/25.9 & -- & 46.1 & 37.3 & 43.7 & 40.4 & 3.80 & 24.1 & 41.9 & 3.68 \\
\textbf{Mean (7 Models)} & \textbf{81.3} & \textbf{41.0/38.3} & \textbf{45.4}$^{*}$ & \textbf{59.3} & \textbf{53.4} & \textbf{49.4} & \textbf{54.6} & \textbf{3.50} & \textbf{22.7} & \textbf{63.7} & \textbf{3.72} \\
\midrule
\tablegroup{12}{\textbf{(b) Realtime-Venus Harness}} \\
DeepSeek-V4.1-Flash & 98.5 & 35.6/38.5 & 75.0 & 72.8 & 50.8 & 64.9 & 86.8 & 4.50 & 22.4 & 88.2 & 4.36 \\
GPT-Realtime-2.1 & 91.0 & 42.2/37.8 & 49.0 & 77.6 & 85.6 & 63.4 & 81.0 & 3.98 & 17.2 & 72.2 & 3.53 \\
MOSS-Live-1.1 & 85.0 & 30.0/20.4 & -- & 32.1 & 12.7 & 51.4 & 39.4 & 4.00 & 10.3 & 34.1 & 3.87 \\
\textbf{Mean (7 Models)} & \textbf{87.6} & \textbf{36.2/29.9} & \textbf{40.6}$^{*}$ & \textbf{52.6} & \textbf{45.0} & \textbf{58.5} & \textbf{63.1} & \textbf{3.72} & \textbf{11.8} & \textbf{54.8} & \textbf{3.65} \\
\midrule
\tablegroup{12}{\textbf{(c) AmphionLive Harness}} \\
DeepSeek-V4.1-Flash & 92.5 & 50.0/50.4 & 63.5 & 61.1 & 56.8 & 59.1 & 82.8 & 4.32 & 29.3 & 82.3 & 4.26 \\
GPT-Realtime-2.1 & 88.0 & 53.3/53.0 & 38.0 & 76.9 & 78.0 & 53.3 & 67.4 & 3.56 & 15.5 & 66.6 & 3.30 \\
MOSS-Live-1.1 & 78.5 & 34.4/28.1 & -- & 44.3 & 34.3 & 50.3 & 37.4 & 3.61 & 13.8 & 41.2 & 3.59 \\
\textbf{Mean (7 Models)} & \textbf{84.9} & \textbf{42.1/37.4} & \textbf{37.8}$^{*}$ & \textbf{55.8} & \textbf{50.4} & \textbf{51.0} & \textbf{58.2} & \textbf{3.63} & \textbf{11.3} & \textbf{51.4} & \textbf{3.66} \\
\bottomrule
\end{tabular}%
}
\end{table}

\textbf{Finding 1: Dual-brain mediation trades raw completion for interaction quality, exposing a wide open-source gap.}
As shown in Table~\ref{tab:main_wavagentbench}, direct back-brain execution maximizes task completion (78.0\% Single-Task E2E) at the cost of poor interaction experience (2.95 UX), whereas introducing a text front-brain trades completion (60.4\%) for substantially higher dialogue quality (4.37 UX). Closed-source native dual-brain systems approach this text front-brain bound, while open-weight baselines lag markedly across both single- and multi-task execution; moreover, native systems outperform external 3-harness averages, highlighting the value of front-brain and harness co-adaptation.

\textbf{Finding 2: Harness protocols induce large performance swings and reverse rankings between single- and multi-task regimes.}
Holding the seven shared front-brains fixed (Table~\ref{tab:harness_heatmap} and Appendix Figure~\ref{fig:harness_dumbbell}), switching harnesses shifts completion by up to 19.0\,pp and flips protocol rankings across task horizons. Realtime-Venus (XML event stream with mid-brain mediation) consistently leads Single-Task E2E (58.5\% mean), whereas Gander (explicit multi-slot task ledger) nearly doubles Multi-Task E2E (22.7\% vs.\ at most 11.8\% for the other harnesses) while leading delegation and relay. Meanwhile, AmphionLive's minimal single-slot interface interferes least with local tool routing, confirming that harness choice is a primary performance factor independent of the front-brain model.

\textbf{Finding 3: Chronicle post-training bridges the open-source gap and compresses cross-harness sensitivity.}
On its native harness, Chronicle-Gander (RL) lifts Gander (Base) by +16.2\,pp on Single-Task E2E alongside broad improvements in turn-level fidelity, user experience, delegation, and relay, with online RL contributing substantial gains over mixed SFT (Appendix Table~\ref{tab:appendix_full_wavagentbench}). Across dual harnesses, Chronicle-Gander (RL) achieves a 54.9\% Single-Task E2E mean, matching or surpassing all six closed-source realtime voice front-brains, while reducing cross-harness spread to 0.3\,pp compared with 9.1\,pp for the shared-model mean (Figure~\ref{fig:harness_dumbbell}).
\subsection{Low-Resource Simulated Back-Brain Experiments}
\label{sec:exp_sim_backbrain}

\textbf{Setup.}
Constructed via Section~\ref{sec:sim_backbrain}, our node-free simulated back-brain eliminates runtime container overhead while holding model initialization, four-bucket data scheduling, and training steps identical on \textbf{Chronicle-Gander}. As shown in Table~\ref{tab:sim_backbrain}, we compare the full live-container pipeline (\textbf{Live-SFT + Live-RL}) against the zero-container simulated pipeline (\textbf{Sim-SFT + Sim-RL}) on the single-task and multi-task end-to-end suites of WavAgentBench.

\begin{table}[t!]
\centering
\caption{Zero-shot sim-to-real comparison between the live-container and zero-container simulated back-brain pipelines on \textbf{Chronicle-Gander} over \textbf{WavAgentBench}.}
\label{tab:sim_backbrain}
\vspace{2pt}
\tablefont
\setlength{\tabcolsep}{2.9pt}
\renewcommand{\arraystretch}{1.05}
\resizebox{\linewidth}{!}{%
\begin{tabular}{l cc ccccc ccc ccc}
\toprule
\tableheader
 & \multicolumn{2}{c}{\textbf{RL Rollout Cost}} & \multicolumn{5}{c}{\textbf{Single-Turn}} & \multicolumn{3}{c}{\textbf{Single-Task E2E (200)}} & \multicolumn{3}{c}{\textbf{Multi-Task E2E (58)}} \\
\cmidrule(lr){2-3}\cmidrule(lr){4-8}\cmidrule(lr){9-11}\cmidrule(lr){12-14}
\tableheader
\textbf{Training Pipeline} & \textbf{Time/Grp$\downarrow$} & \textbf{Speedup$\uparrow$} & \textbf{Chat$\uparrow$} & \textbf{Tool$\uparrow$} & \textbf{Relay$\uparrow$} & \textbf{S-Del$\uparrow$} & \textbf{M-Del$\uparrow$} & \textbf{Succ.$\uparrow$} & \textbf{Turn$\uparrow$} & \textbf{UX$\uparrow$} & \textbf{Succ.$\uparrow$} & \textbf{Turn$\uparrow$} & \textbf{UX$\uparrow$} \\
\midrule
Live-SFT + Live-RL & 1,533.8\,s & $1.00\times$ & \textbf{77.5} & 30.0/19.3 & \textbf{85.5} & \textbf{68.9} & \textbf{55.5} & 54.7 & \textbf{66.6} & \textbf{3.72} & 12.1 & \textbf{64.6} & \textbf{3.79} \\
\oursrow
\textbf{Sim-SFT + Sim-RL} & \textbf{20.8\,s} & \textbf{73.85$\times$} & 59.0 & \textbf{34.4/20.7} & 66.0 & 65.0 & 33.1 & \textbf{58.7} & 56.3 & 3.42 & \textbf{16.0} & 52.2 & 3.28 \\
\bottomrule
\end{tabular}%
}
\end{table}

\textbf{Results.}
Table~\ref{tab:sim_backbrain} shows that the zero-container simulated back-brain cuts per-group RL rollout time from 1,533.8\,s to 20.8\,s ($73.85\times$ speedup) while improving zero-shot live-Docker completion on both Single-Task E2E (58.7\% vs.\ 54.7\%) and Multi-Task E2E (16.0\% vs.\ 12.1\%), benefiting from cleaner credit signals free of solver noise and container timeouts. However, reply-oriented metrics (Chat, Relay, Turn, and UX) drop consistently, as compact specification-driven simulated events lack the noisy diversity of real execution logs, leading to more formulaic spoken replies. Furthermore, disabling the information firewall and deterministic violation short-circuiting triggers severe sim-to-real collapse, dropping Single-Task E2E to 22.0\% and Multi-Task E2E to 0.0\% (Appendix Table~\ref{tab:analysis_antihacking}).
\subsection{Mechanism Analysis for Dual-Brain Post-Training}
\label{sec:exp_analysis}

We conduct two core mechanism analyses covering trajectory synthesis paradigms and harness protocol attribution. Additional controlled analyses on multi-model role pools, Stage-2 SFT routing-balance ablations, and simulated back-brain anti-hacking safeguards appear in Appendix~\ref{sec:app_analysis}.

\subsubsection{Trajectory Synthesis Paradigms and Human Consistency}
\label{sec:exp_analysis_synth}

\textbf{Setup.}
To evaluate trajectory fidelity and human alignment across synthesis paradigms, three human experts interact with the front-brain and live back-brain following 50 user behavior specifications to collect real human reference trajectories. Across the required nodes of these 50 shared specifications, we compare static LLM scripts, a fixed-turn simulator, our agentic user simulator, and real human interactions on valid response rate to back-brain queries, asynchronous concurrent event coverage, and human behavioral consistency (Table~\ref{tab:analysis_synthesis}).

\begin{table}[t!]
\centering
\caption{Trajectory fidelity and human consistency across synthesis paradigms on 50 specifications.}
\label{tab:analysis_synthesis}
\vspace{2pt}
\tablefont
\setlength{\tabcolsep}{9.0pt}
\renewcommand{\arraystretch}{1.05}
\resizebox{0.84\linewidth}{!}{%
\begin{tabular}{l ccc}
\toprule
\tableheader
\textbf{Trajectory Source} & \textbf{B-Query$\uparrow$} {\tiny(\%)} & \textbf{Async Cov.$\uparrow$} {\tiny(\%)} & \textbf{Human Cons.$\uparrow$} {\tiny(\%)} \\
\midrule
Static LLM Scripts & \textbf{100} & 36 & 18 \\
Fixed-Turn Simulator & 48 & 64 & 46 \\
\oursrow
\textbf{Agentic User Simulator (Ours)} & \textbf{100} & \textbf{100} & \textbf{84} \\
\midrule
Real Human Trajectories (Ref.) & 100 & 100 & -- \\
\bottomrule
\end{tabular}%
}
\end{table}

\textbf{Results.}
As shown in Table~\ref{tab:analysis_synthesis}, static LLM scripts trivially answer their own scripted queries (100\% B-Query) but fail to capture live asynchronous dynamics (36\% Async Cov.) and diverge sharply from human behavior (18\% Human Cons.). Fixed-turn simulation improves asynchronous coverage (64\%) yet frequently collides with live back-brain queries, dropping B-Query to 48\% and capping human consistency at 46\%. In contrast, our agentic user simulator matches human experts on both B-Query (100\%) and Async Cov.\ (100\%) while achieving 84\% human consistency, confirming its fidelity for closed-loop training and evaluation.

\subsubsection{Harness Protocol Attribution and Dual-Harness Adaptation}
\label{sec:exp_analysis_harness}

\textbf{Setup.}
We analyze harness design along two axes in Table~\ref{tab:analysis_harness}: (1)~comparing Gander, Realtime-Venus, and AmphionLive across the 7-model shared means from Appendix Table~\ref{tab:appendix_full_wavagentbench} together with average interaction turns and completed-sample backend token cost (averaged over DeepSeek-V4.1-Flash and GPT-Realtime-2.1, which report full single- and multi-task efficiency logs); and (2)~comparing single-harness (Gander only) against dual-harness (Gander + Realtime-Venus) trained \textbf{Chronicle-Gander} across both target harnesses.

\begin{table}[t!]
\centering
\caption{Harness structure attribution (top) and dual-harness adaptation on \textbf{Chronicle-Gander} (bottom) over \textbf{WavAgentBench}. $^{\dagger}$Averaged over DeepSeek-V4.1-Flash and GPT-Realtime-2.1 on completed trajectories.}
\label{tab:analysis_harness}
\vspace{2pt}
\tablefont
\setlength{\tabcolsep}{4.0pt}
\renewcommand{\arraystretch}{1.05}
\resizebox{\linewidth}{!}{%
\begin{tabular}{l ccccc}
\toprule
\tableheader
\multicolumn{6}{l}{\textbf{(a) Harness Attribution: 7-Model Mean Performance \& Backend Execution Cost}} \\
\midrule
\textbf{Harness Protocol} & \textbf{S-Del / M-Del$\uparrow$} & \textbf{S-E2E / M-E2E$\uparrow$} & \textbf{E2E Turn$\uparrow$} {\tiny(S/M)} & \textbf{Avg.\ Turns$^{\dagger}$} {\tiny(S/M)} & \textbf{Back Tokens$^{\dagger}$} {\tiny(S/M)} \\
\midrule
Gander Harness & \textbf{59.3} / \textbf{53.4} & 49.4 / \textbf{22.7} & 54.6 / \textbf{63.7} & 8.1 / \textbf{10.5} & 113K / \textbf{357K} \\
Realtime-Venus Harness & 52.6 / 45.0 & \textbf{58.5} / 11.8 & \textbf{63.1} / 54.8 & \textbf{7.5} / 12.4 & \textbf{86K} / 1,269K \\
AmphionLive Harness & 55.8 / 50.4 & 51.0 / 11.3 & 58.2 / 51.4 & 8.4 / 12.5 & 119K / 1,278K \\
\midrule
\tableheader
\multicolumn{6}{l}{\textbf{(b) Dual-Harness Adaptation on Chronicle-Gander}} \\
\midrule
\textbf{Training Harness} & \textbf{Gander Succ.$\uparrow$} {\tiny(S/M)} & \textbf{Gander Turn$\uparrow$} {\tiny(S/M)} & \textbf{Venus Succ.$\uparrow$} {\tiny(S/M)} & \textbf{Venus Turn$\uparrow$} {\tiny(S/M)} & \textbf{$\Delta$S-E2E$\downarrow$} \\
\midrule
Single-Harness (Gander Only) & \textbf{63.7} / \textbf{18.2} & \textbf{68.3} / 63.7 & 10.0 / 0.0 & 22.6 / 18.3 & 53.7 \\
\oursrow
\textbf{Dual-Harness (Gander + Realtime-Venus)} & 54.7 / 12.1 & 66.6 / \textbf{64.6} & \textbf{55.0} / \textbf{5.2} & \textbf{43.6} / \textbf{38.8} & \textbf{0.3} \\
\bottomrule
\end{tabular}%
}
\end{table}

\textbf{Results.}
Table~\ref{tab:analysis_harness}(a) shows an efficiency-complexity trade-off: for simpler single-task workflows, direct forwarding via Realtime-Venus achieves both peak completion (58.5\%) and lowest cost (86K tokens), whereas for complex multi-task workflows, front-brain state structuring via Gander's multi-slot ledger nearly doubles completion (22.7\% vs.\ 11.3\%--11.8\%) while cutting backend tokens by 3.6$\times$ (357K vs.\ 1,269K--1,278K). In Table~\ref{tab:analysis_harness}(b), Gander-only training collapses on Realtime-Venus (10.0\%/0.0\%, 53.7\,pp spread), whereas dual-harness training restores Realtime-Venus (55.0\% S-E2E) and shrinks cross-harness spread to 0.3\,pp.
\subsection{Reinforcement Learning Ablations}
\label{sec:exp_rl_ablation}

\textbf{Setup.}
To isolate each reward and credit-assignment component in Section~\ref{sec:stage3_rl}, we evaluate three groups of variants on WavAgentBench (Table~\ref{tab:rl_ablation}): (1)~\emph{baseline reward paradigms} using only per-turn scoring (\emph{Per-Turn Only}) or only native terminal rewards (\emph{Terminal-Only GRPO})~\citep{shao2024deepseekmathpushinglimitsmathematical}; (2)~\emph{single-component ablations} either extending process rewards to all front-brain replies while retaining terminal rewards and Sibling Branching (w/o Predicate Graph Filtering) or removing Sibling Branching counterfactual replay; and (3)~our complete five-channel \emph{Chronicle-Gander (RL)}.

\begin{table}[t!]
\centering
\caption{Reinforcement learning ablations on \textbf{Chronicle-Gander} evaluated inside live Docker containers on \textbf{WavAgentBench}.}
\label{tab:rl_ablation}
\vspace{2pt}
\tablefont
\setlength{\tabcolsep}{3.1pt}
\renewcommand{\arraystretch}{1.05}
\resizebox{\linewidth}{!}{%
\begin{tabular}{l ccccc ccc ccc}
\toprule
\tableheader
 & \multicolumn{5}{c}{\textbf{Single-Turn}} & \multicolumn{3}{c}{\textbf{Single-Task E2E (200)}} & \multicolumn{3}{c}{\textbf{Multi-Task E2E (58)}} \\
\cmidrule(lr){2-6}\cmidrule(lr){7-9}\cmidrule(lr){10-12}
\tableheader
\textbf{RL Variant} & \textbf{Chat$\uparrow$} & \textbf{Tool$\uparrow$} & \textbf{Relay$\uparrow$} & \textbf{S-Del$\uparrow$} & \textbf{M-Del$\uparrow$} & \textbf{Succ.$\uparrow$} & \textbf{Turn$\uparrow$} & \textbf{UX$\uparrow$} & \textbf{Succ.$\uparrow$} & \textbf{Turn$\uparrow$} & \textbf{UX$\uparrow$} \\
\midrule
Chronicle-Gander (SFT) & 74.0 & 28.9/17.0 & \textbf{88.0} & 68.1 & 42.8 & 42.6 & 54.3 & 3.58 & \textbf{12.1} & 60.5 & 3.69 \\
\midrule
\tablegroup{12}{\textbf{Baseline Reward}} \\
Per-Turn Only & 51.0 & 15.6/10.4 & 70.5 & 47.1 & 9.3 & 20.4 & 1.3 & 1.92 & 0.0 & 12.0 & 1.27 \\
Terminal-Only GRPO & 61.0 & 23.3/14.8 & 83.5 & 58.6 & 28.0 & 39.9 & 38.3 & 3.04 & 1.7 & 43.0 & 3.38 \\
\midrule
\tablegroup{12}{\textbf{Single-Component Mechanism Ablations}} \\
w/o Predicate Graph Filtering & 53.5 & 25.6/18.5 & 87.5 & 60.3 & 45.3 & 48.6 & 60.9 & 3.61 & 10.3 & 64.0 & 3.59 \\
w/o Sibling Branching & 69.0 & 27.8/11.9 & 78.0 & \textbf{76.4} & 33.9 & 45.4 & 57.2 & \textbf{3.73} & 10.3 & \textbf{67.3} & 3.62 \\
\midrule
\oursrow
\textbf{Chronicle-Gander (RL)} & \textbf{77.5} & \textbf{30.0/19.3} & 85.5 & 68.9 & \textbf{55.5} & \textbf{54.7} & \textbf{66.6} & 3.72 & \textbf{12.1} & 64.6 & \textbf{3.79} \\
\bottomrule
\end{tabular}%
}
\end{table}

\textbf{Results.}
As shown in Table~\ref{tab:rl_ablation}, both baseline reward paradigms underperform the SFT initialization (42.6\% Single-Task E2E and 12.1\% Multi-Task E2E): Per-Turn Only collapses severely (20.4\% / 0.0\% E2E, 1.3\% Turn) under ungrounded turn-level optimization, while Terminal-Only GRPO stalls at 39.9\% / 1.7\% due to sparse credit assignment. Combining decoupled process and counterfactual signals resolves both failure modes, lifting Chronicle-Gander (RL) to 54.7\% Single-Task E2E, 66.6\% Turn, and 55.5\% M-Del. Extending process rewards to all replies reduces S-E2E by 6.1\,pp and Chat by 24.0\,pp. Removing Sibling Branching reduces S-E2E by 9.3\,pp and M-Del by 21.6\,pp.
\subsection{Evaluation on External Spoken, Full-Duplex, and Voice-Agent Benchmarks}
\label{sec:exp_external}

\textbf{Setup.}
To verify that our three-stage collaborative post-training preserves foundational spoken understanding, full-duplex control, and tool-use abilities, we evaluate \textbf{Chronicle-Gander} against its base model and open-weight full-duplex references across four external benchmarks: \textbf{VoiceBench} (9-split macro average in standalone front-brain mode), \textbf{Full-Duplex-Bench~v3} (\textbf{FDB~v3}, streaming tool calling and full-duplex turn control over 100 scenarios), \textbf{$\tau$-Voice~1.0} (278 tasks, with \texttt{delegate} available in our runs), and \textbf{$\tau$-Voice~2.0} (150 multi-turn English tasks under dual-brain delegation with the identical frozen back-brain). Appendix~\ref{sec:app_external} (Tables~\ref{tab:voicebench_spokenqa}--\ref{tab:tau_voice_2}) reports selected splits and comparisons with closed-source APIs and turn-based omni models.

\paragraph{Results.}
Chronicle-Gander improves the VoiceBench macro average from 68.9 to 72.7, with consistent gains across all five reported splits and the largest improvement on IFEval (+15.1\,pp). On FDB~v3, tool selection F1 rises from 75.9\% to 92.7\% and strict Pass@1 from 40.0\% to 57.0\%, while premature interruptions and filler rates decline substantially despite a modest drop in turn-taking accuracy. Standalone $\tau$-Voice~1.0 Pass@1 improves from 13.3\% to 14.7\%. Under dual-brain delegation, Chronicle-Gander achieves 38.7\% mean Pass@1 on $\tau$-Voice~2.0, exceeding AmphionLive's three-domain mean by 14.0\,pp. These results demonstrate that collaborative post-training preserves foundational spoken capabilities while improving tool execution and agentic collaboration.
\section{Related Work}
\label{sec:related_work}

\textbf{Real-Time Full-Duplex and Omni-Modal Interaction.}
Recent work has shifted spoken dialogue from turn-based pipelines toward full-duplex, omni-modal interaction. Moshi~\cite{defossez2024moshispeechtextfoundationmodel} models speech and text as a joint streaming sequence, MiniCPM-o~4.5~\cite{cui2026minicpmo45realtimefullduplex} extends this paradigm to continuous audio-visual perception, and MOSS-VL-Realtime~\cite{wang2026mossvltechnicalreport} enables perceiving while generating through gated cross-attention and lightweight realtime supervision over speaking, silence, and revision. While these models provide strong low-latency perception and dialogue, they operate as standalone assistants without explicit coordination with an asynchronous execution agent. Chronicle builds on these full-duplex foundations and trains the front-brain to route requests and mediate long-horizon execution with a separate back-brain.

\textbf{Dual-Brain Voice Agents and Asynchronous Delegation.}
To decouple real-time interaction from deep reasoning, Gander~\cite{orantqing2026multimodalduplexinteractionagent}, Realtime-Venus~\cite{antgroup2026realtimevenusfullduplexinteractionasynchronous}, and AmphionLive~\cite{li2026amphionliveopensourcefullduplexvoice} pair a full-duplex front-brain with an asynchronous generalist back-brain via a coordination runtime. DuplexAgent-RSI~\cite{shen2026duplexagentrsirecursiveharnessimprovement} further improves modular harness code through recursive search over simulated dialogues. However, these systems either remain bound to a single harness or tune harness logic while keeping the front-brain fixed. In contrast, Chronicle jointly post-trains the front-brain across heterogeneous harnesses (Gander and Realtime-Venus), learning collaborative routing and cross-harness adaptability directly in model weights.

\textbf{Benchmarks for Voice Agents.}
Existing benchmarks evaluate voice agents along separate axes: VoiceBench~\cite{chen-etal-2026-voicebench} and WavBench~\cite{li2026wavbenchbenchmarkingreasoningcolloquialism} assesses turn-based spoken knowledge and instruction following; Full-Duplex-Bench~v3~\cite{lin2026fullduplexbenchv3benchmarkingtooluse} probes streaming tool calling and turn-taking under disfluency; VoiceAgentBench~\cite{jain2026voiceagentbenchvoiceassistantsready} targets single-model audio agency; and $\tau$-Voice~1.0/2.0~\cite{ray2026tauvoicebenchmarkingfullduplexvoice,ray2026taumultilingualbenchmarkingvoiceagents} and DuplexWorld~\cite{bhosale2026duplexworldvoiceagentshelp} test end-to-end tasks in domain sandboxes. None jointly evaluates hierarchical routing, bidirectional post-delegation mediation, and concurrent multi-task dispatch while decoupling front-brain capability from harness design. WavAgentBench fills this gap with harness-agnostic single-turn and live-sandbox end-to-end evaluations, enabling fair comparison across front-brains, harnesses, and integrated systems.

\textbf{User Simulation and Agentic Reinforcement Learning.}
Scalable agent training relies on user simulators and reinforcement learning. $\tau$-bench and $\tau^2$-bench~\cite{yao2024taubenchbenchmarktoolagentuserinteraction,barres2025tau2benchevaluatingconversationalagents} evaluate tool-using agents against turn-based simulated users in dual-control environments, Agent World Model~\cite{pmlr-v306-wang26jh} synthesizes executable environments for agentic RL, and Group-in-Group Policy Optimization~\cite{feng2025groupingrouppolicyoptimizationllm} improves multi-turn credit assignment. However, turn-based text simulators cannot monitor live sandboxes or trigger asynchronous interventions, and terminal-only rewards provide sparse supervision over long dual-brain episodes. Chronicle pairs offline user specifications with an online read-only agentic user simulator (alongside an optional simulated back-brain for fast rollouts), and combines Predicate Graph process rewards with Sibling Branching replay to assign turn-level credit to pivotal delegation decisions.

\section{Conclusion and Limitations}
\label{sec:conclusion}

\textbf{Conclusion.}
We present \textbf{Chronicle} and \textbf{WavAgentBench}, a unified data synthesis, post-training, and evaluation framework for real-time dual-brain voice agents. We formalize the front-brain's routing, mediation, and multi-task behavior space in \textbf{WavAgentBench}, build a live-sandbox closed-loop pipeline driven by a specification-grounded \textbf{agentic user simulator} alongside a $73.85\times$-faster \textbf{simulated back-brain}, and introduce a three-stage SFT and online RL recipe combining \textbf{Predicate Graph} process rewards with \textbf{Sibling Branching} counterfactual replay. Post-trained models substantially outperform base models, match frontier closed-source realtime voice models across harnesses, and preserve foundational spoken and full-duplex capabilities. We open-source the complete framework, benchmark, data, and model weights.

\textbf{Limitations.}
Several limitations remain for future investigation. \textbf{First, gap to fully continuous real-world full-duplex interaction:} although our post-training mixes continuous 1\,s streaming duplex data, our closed-loop dual-brain rollouts and WavAgentBench end-to-end evaluations still operate over turn-delimited speech delivery and TTS-synthesized audio rather than continuous acoustic streams with overlapping speech, mid-utterance barge-ins during backend relays, and real-world background noise. \textbf{Second, uncharacterized scaling trade-offs with low-level duplex control:} while collaborative post-training improves tool-calling accuracy and spoken instruction following across external benchmarks, we observe a modest decline in turn-taking rate on Full-Duplex-Bench~v3 (from 100.0\% to 93.0\%) and have not yet systematically studied how scaling collaborative SFT and RL data affects fine-grained full-duplex behaviors such as turn-taking latency, backchanneling, and interruption recovery. 

{\raggedright\bibliography{ref}}

\clearpage
\appendix
\begin{table}[p]
\centering
\caption{Complete per-harness evaluation results across all models on \textbf{WavAgentBench}. All metrics are reported in percentage (\%) except interaction experience (\textbf{UX}, 1--5 scale). \textbf{Single-Turn} reports contextual direct chat (\textbf{Chat}, 100), local tool use (\textbf{Tool}, 90, Native Verification / Completion Score), backend relay (\textbf{Relay}, 100), single-task delegation (\textbf{S-Del}, 400, Overall with Code/General in parentheses), and multi-task delegation (\textbf{M-Del}, 59). \textbf{Single-Task E2E} (200) reports continuous task completion (\textbf{Succ.}, Overall with Code/General in parentheses), turn-level score (\textbf{Turn}), and \textbf{UX}; \textbf{Multi-Task E2E} (58) reports overall \textbf{Succ.}, \textbf{Turn}, and \textbf{UX}. ``--'' denotes settings unsupported by native. $^{*}$Relay mean averages over the 4 models supporting static backend-return injection.}
\label{tab:appendix_full_wavagentbench}
\vspace{2pt}
\scriptsize
\color{tableText}
\setlength{\tabcolsep}{3.1pt}
\renewcommand{\arraystretch}{1.04}
\begin{minipage}{\linewidth}
\renewcommand{\thempfootnote}{\arabic{mpfootnote}}
\resizebox{\linewidth}{!}{%
\begin{tabular}{l ccccc ccc ccc}
\toprule
\tableheader
 & \multicolumn{5}{c}{\textbf{Single-Turn}} & \multicolumn{3}{c}{\textbf{Single-Task E2E (200)}} & \multicolumn{3}{c}{\textbf{Multi-Task E2E (58)}} \\
\cmidrule(lr){2-6}\cmidrule(lr){7-9}\cmidrule(lr){10-12}
\tableheader
\textbf{Harness / Front-Brain Model} & \textbf{Chat$\uparrow$} & \textbf{Tool$\uparrow$} & \textbf{Relay$\uparrow$} & \textbf{S-Del$\uparrow$} {\tiny(C/G)} & \textbf{M-Del$\uparrow$} & \textbf{Succ.$\uparrow$} {\tiny(C/G)} & \textbf{Turn$\uparrow$} & \textbf{UX$\uparrow$} & \textbf{Succ.$\uparrow$} & \textbf{Turn$\uparrow$} & \textbf{UX$\uparrow$} \\
\midrule
\tablegroup{12}{\textbf{Direct Text Back-Brain Upper Bound}} \\
Qwen3.8-Max\footnote{\url{https://www.alibabacloud.com/help/en/model-studio/qwen3-8-max}} (Direct Back-Brain) & -- & 57.8/56.3 & -- & -- & -- & 78.0\,{\tiny(70.0/86.1)} & -- & 2.95 & 32.8 & -- & 3.06 \\
\midrule
\tablegroup{12}{\textbf{(a) Gander Harness}} \\
\textit{Text:} DeepSeek-V4.1-Flash\footnote{\url{https://www.deepseek.com/en/news/deepseek-v4-1-flash/}} & 94.5 & 47.8/50.0 & 75.0 & 78.8\,{\tiny(82.2/75.6)} & 68.6 & 57.1\,{\tiny(61.0/53.1)} & 80.6 & 4.28 & 31.0 & 89.1 & 4.32 \\
Qwen-Audio-3.1-Live\footnote{\url{https://www.alibabacloud.com/help/en/model-studio/qwen-audio-3-1-live}} & 54.0 & 32.2/33.0 & -- & 54.8\,{\tiny(58.9/51.1)} & 54.2 & 51.8\,{\tiny(52.0/51.6)} & 56.7 & 2.69 & 22.9 & 57.5 & 3.18 \\
MOSS-Live-1.1 \footnote{\url{https://platform.moss.cn/en/docs/models/moss-live-1.1}}& 84.0 & 34.4/25.9 & -- & 46.1\,{\tiny(45.3/46.9)} & 37.3 & 43.7\,{\tiny(56.0/31.4)} & 40.4 & 3.80 & 24.1 & 41.9 & 3.68 \\
Qwen3.8-Omni-Flash-Realtime \footnote{\url{https://www.alibabacloud.com/help/en/model-studio/realtime}}& 86.0 & 44.4/38.1 & 26.0 & 59.9\,{\tiny(60.0/59.8)} & 41.9 & 50.7\,{\tiny(56.0/45.4)} & 53.2 & 3.45 & 19.0 & 66.2 & 3.71 \\
GPT-Realtime-2.1 \footnote{\url{https://developers.openai.com/api/docs/models/gpt-realtime-2.1}}& 86.5 & 61.1/67.0 & 47.5 & 70.2\,{\tiny(75.1/65.7)} & 61.0 & 46.1\,{\tiny(55.0/37.2)} & 54.9 & 3.45 & 25.9 & 73.8 & 3.53 \\
Gemini-3.8-Live \footnote{\url{https://docs.cloud.google.com/gemini/platform/models/gemini/3-8-live}}& 80.5 & 28.9/17.4 & 33.0 & 32.9\,{\tiny(29.3/36.1)} & 38.6 & 47.6\,{\tiny(58.0/37.2)} & 38.8 & 3.09 & 10.2 & 53.7 & 3.28 \\
Doubao-Seed-Realtime-1.0 \footnote{\url{https://docs.volcengine.com/docs/doubao-voice/seedrealtime}}& 83.5 & 37.8/36.7 & -- & 72.2\,{\tiny(74.7/70.0)} & 72.0 & 48.5\,{\tiny(55.0/41.9)} & 57.4 & 3.71 & 25.9 & 63.6 & 4.34 \\
\rowcolor{jBlueTint}
\textbf{Mean (7 Shared Models)} & \textbf{81.3} & \textbf{41.0/38.3} & \textbf{45.4}$^{*}$ & \textbf{59.3}\,{\tiny(60.8/57.9)} & \textbf{53.4} & \textbf{49.4}\,{\tiny(56.1/42.5)} & \textbf{54.6} & \textbf{3.50} & \textbf{22.7} & \textbf{63.7} & \textbf{3.72} \\
\oursrow
\textbf{Chronicle-Gander (SFT)} & 74.0 & 28.9/17.0 & 88.0 & 68.1\,{\tiny(69.2/67.1)} & 42.8 & 42.6\,{\tiny(38.0/47.2)} & 54.3 & 3.58 & 12.1 & 60.5 & 3.69 \\
\oursrow
\textbf{Chronicle-Gander (RL)} & 77.5 & 30.0/19.3 & 85.5 & 68.9\,{\tiny(70.0/67.9)} & 55.5 & 54.7\,{\tiny(66.0/43.3)} & 66.6 & 3.72 & 12.1 & 64.6 & 3.79 \\
\oursrow
\textbf{Chronicle-Realtime-Venus (RL)} & 81.0 & 28.9/22.2 & 86.5 & 80.5\,{\tiny(80.8/80.2)} & 50.4 & 48.8\,{\tiny(53.0/44.6)} & 59.2 & 3.21 & 10.3 & 76.2 & 3.93 \\
\midrule
\tablegroup{12}{\textbf{(b) Realtime-Venus Harness}} \\
\textit{Text:} DeepSeek-V4.1-Flash & 98.5 & 35.6/38.5 & 75.0 & 72.8\,{\tiny(70.5/74.8)} & 50.8 & 64.9\,{\tiny(61.0/68.7)} & 86.8 & 4.50 & 22.4 & 88.2 & 4.36 \\
Qwen-Audio-3.1-Live & 85.0 & 48.9/38.9 & -- & 46.2\,{\tiny(47.2/45.2)} & 48.7 & 57.4\,{\tiny(50.0/64.8)} & 60.2 & 2.83 & 14.3 & 50.2 & 3.03 \\
MOSS-Live-1.1 & 85.0 & 30.0/20.4 & -- & 32.1\,{\tiny(25.3/38.2)} & 12.7 & 51.4\,{\tiny(68.0/34.8)} & 39.4 & 4.00 & 10.3 & 34.1 & 3.87 \\
Qwen3.8-Omni-Flash-Realtime & 88.0 & 30.0/22.2 & 20.0 & 49.1\,{\tiny(46.1/51.8)} & 35.2 & 58.7\,{\tiny(57.0/60.4)} & 48.7 & 3.57 & 0.0 & 48.1 & 3.52 \\
GPT-Realtime-2.1 & 91.0 & 42.2/37.8 & 49.0 & 77.6\,{\tiny(81.3/74.2)} & 85.6 & 63.4\,{\tiny(59.0/67.7)} & 81.0 & 3.98 & 17.2 & 72.2 & 3.53 \\
Gemini-3.8-Live & 85.0 & 20.0/17.4 & 18.5 & 41.8\,{\tiny(40.0/43.3)} & 43.2 & 58.2\,{\tiny(51.0/65.4)} & 57.8 & 3.30 & 8.4 & 47.2 & 3.25 \\
Doubao-Seed-Realtime-1.0 & 81.0 & 46.7/34.1 & -- & 48.7\,{\tiny(41.8/54.9)} & 39.0 & 55.6\,{\tiny(48.0/63.2)} & 68.0 & 3.85 & 10.3 & 43.7 & 3.97 \\
\rowcolor{jBlueTint}
\textbf{Mean (7 Shared Models)} & \textbf{87.6} & \textbf{36.2/29.9} & \textbf{40.6}$^{*}$ & \textbf{52.6}\,{\tiny(50.3/54.6)} & \textbf{45.0} & \textbf{58.5}\,{\tiny(56.3/60.7)} & \textbf{63.1} & \textbf{3.72} & \textbf{11.8} & \textbf{54.8} & \textbf{3.65} \\
\oursrow
\textbf{Chronicle-Gander (RL)} & 77.0 & 44.4/41.1 & 67.0 & 57.8\,{\tiny(56.2/59.2)} & 18.6 & 55.0\,{\tiny(63.0/47.0)} & 43.6 & 3.62 & 5.2 & 38.8 & 3.23 \\
\oursrow
\textbf{Chronicle-Realtime-Venus (RL)} & 84.5 & 40.0/37.0 & 76.5 & 56.7\,{\tiny(53.9/59.2)} & 38.1 & 52.0\,{\tiny(58.0/46.0)} & 57.5 & 3.43 & 10.3 & 40.1 & 2.76 \\
\midrule
\tablegroup{12}{\textbf{(c) AmphionLive Harness}} \\
\textit{Text:} DeepSeek-V4.1-Flash & 92.5 & 50.0/50.4 & 63.5 & 61.1\,{\tiny(58.2/63.7)} & 56.8 & 59.1\,{\tiny(60.0/58.2)} & 82.8 & 4.32 & 29.3 & 82.3 & 4.26 \\
Qwen-Audio-3.1-Live & 81.5 & 33.3/28.9 & -- & 63.7\,{\tiny(66.7/61.0)} & 58.1 & 49.4\,{\tiny(54.0/44.8)} & 77.1 & 3.47 & 9.4 & 45.7 & 3.80 \\
MOSS-Live-1.1 & 78.5 & 34.4/28.1 & -- & 44.3\,{\tiny(43.2/45.4)} & 34.3 & 50.3\,{\tiny(56.0/44.7)} & 37.4 & 3.61 & 13.8 & 41.2 & 3.59 \\
Qwen3.8-Omni-Flash-Realtime & 88.0 & 37.8/27.8 & 23.0 & 48.1\,{\tiny(43.2/52.5)} & 22.9 & 51.7\,{\tiny(51.0/52.3)} & 47.1 & 3.61 & 1.7 & 44.8 & 3.42 \\
GPT-Realtime-2.1 & 88.0 & 53.3/53.0 & 38.0 & 76.9\,{\tiny(78.0/76.0)} & 78.0 & 53.3\,{\tiny(52.0/54.7)} & 67.4 & 3.56 & 15.5 & 66.6 & 3.30 \\
Gemini-3.8-Live & 81.0 & 38.9/31.1 & 26.5 & 53.6\,{\tiny(48.9/57.9)} & 66.1 & 49.3\,{\tiny(44.0/54.6)} & 50.2 & 2.74 & 2.4 & 41.6 & 3.44 \\
Doubao-Seed-Realtime-1.0 & 84.5 & 46.7/42.2 & -- & 42.8\,{\tiny(37.0/48.1)} & 36.9 & 44.1\,{\tiny(47.0/41.2)} & 45.6 & 4.10 & 6.9 & 37.7 & 3.81 \\
\rowcolor{jBlueTint}
\textbf{Mean (7 Shared Models)} & \textbf{84.9} & \textbf{42.1/37.4} & \textbf{37.8}$^{*}$ & \textbf{55.8}\,{\tiny(53.6/57.8)} & \textbf{50.4} & \textbf{51.0}\,{\tiny(52.0/50.1)} & \textbf{58.2} & \textbf{3.63} & \textbf{11.3} & \textbf{51.4} & \textbf{3.66} \\
\midrule
\tablegroup{12}{\textbf{(d) Native / Default Harness} (Each System's Built-In Default Coordination Mode)} \\
GPT-Live-1 (Native) & 76.0 & -- & -- & 64.2\,{\tiny(66.6/62.1)} & 77.1 & 61.3\,{\tiny(54.0/68.7)} & 74.8 & 3.43 & 29.3 & 71.8 & 3.51 \\
Qwen-Audio-3.1-Live (Native) & 79.5 & 31.1/25.9 & -- & 60.7\,{\tiny(61.4/60.0)} & 67.4 & 62.1\,{\tiny(57.0/67.2)} & 74.6 & 3.35 & 20.7 & 69.7 & 3.49 \\
MOSS-Live-1.1 (Native) & 77.0 & 33.3/27.8 & -- & 40.3\,{\tiny(33.0/46.9)} & 25.0 & 41.9\,{\tiny(50.0/33.8)} & 49.2 & 3.92 & 10.3 & 48.0 & 4.04 \\
AmphionLive (Native) & 66.5 & 24.4/28.5 & 15.5 & 64.8\,{\tiny(67.8/62.1)} & 47.5 & 48.7\,{\tiny(46.0/51.4)} & 54.5 & 3.34 & 8.6 & 46.6 & 2.74 \\
Realtime-Venus (Base, Native) & 52.0 & 23.3/19.6 & 20.0 & 22.6\,{\tiny(20.0/24.9)} & 13.1 & 41.9\,{\tiny(58.0/25.7)} & 31.9 & 2.41 & 0.0 & 25.6 & 2.60 \\
Gander (Base, Native) & 80.0 & 14.4/3.7 & 45.5 & 30.2\,{\tiny(26.7/33.3)} & 7.6 & 38.5\,{\tiny(38.0/39.1)} & 18.9 & 2.38 & 6.9 & 52.3 & 2.72 \\
\oursrow
\textbf{Chronicle-Gander (RL)} & 77.5 & 30.0/19.3 & 85.5 & 68.9\,{\tiny(70.0/67.9)} & 55.5 & 54.7\,{\tiny(66.0/43.3)} & 66.6 & 3.72 & 12.1 & 64.6 & 3.79 \\
\oursrow
\textbf{Chronicle-Realtime-Venus (RL)} & 84.5 & 40.0/37.0 & 76.5 & 56.7\,{\tiny(53.9/59.2)} & 38.1 & 52.0\,{\tiny(58.0/46.0)} & 57.5 & 3.43 & 10.3 & 40.1 & 2.76 \\
\bottomrule
\end{tabular}%
}
\end{minipage}
\end{table}

\section{WavAgentBench Protocol, Construction, and Rubric Details}
\label{sec:app_benchmark}

\subsection{Multi-Task Single-Turn Dynamic Rendering Modes}
Because concurrent multi-task protocols diverge across dual-brain systems (symbolic task handles, integer process IDs, or single-slot interfaces without task identifiers), canonical snapshots attach both a neutral symbolic handle and a sequential slot index to active tasks and backend events, dynamically rendered and scored under three modes to preserve each model's native training distribution:
\begin{itemize}
    \item \textbf{Multi-slot handle addressing:} Maps neutral handles directly to system task names, paired tool slots, or XML task attributes, verifying exact target routing without cross-task bleed or omission.
    \item \textbf{Indexed process addressing:} Maps sequential slot indices one-to-one to external process IDs, validating dispatch accuracy per process slot.
    \item \textbf{Single-slot multiplexing:} Keeps the native single-entry tool schema intact and, solely when two or more concurrent tasks are active, prepends a lightweight natural-language task tag to asynchronous backend responses for disambiguation (leaving single-task samples unchanged with zero distribution shift). Judges verify whether natural-language delegations preserve and distinguish each task's goals and constraints, penalizing only genuine architectural failures such as dropping a task, overwriting constraints across tasks, or failing to operate on one task independently.
\end{itemize}

\subsection{Source Benchmarks, Multi-Task Stratification, and Quality Gates}
\textbf{Source Benchmarks (15 total).} \textsc{WavAgentBench} gathers source trajectories, frozen Docker environments, and native verifiers from 8 software engineering benchmarks (SWE-TaskFlow~\citep{slinko2026codingagentbenchmarksmatchusers}, SWE-bench / SWE-bench Lite~\citep{jimenez2024swebenchlanguagemodelsresolve}, SWE-bench Pro~\citep{deng2025swebenchproaiagents}, Multi-SWE-bench~\citep{zan2025multiswebenchmultilingualbenchmarkissue}, SWE-PolyBench~\citep{rashid2025swepolybenchmultilanguagebenchmarkrepository}, SWE-Together,~\citep{wu2026swetogetherevaluatingcodingagents}, SWE-Interact~\citep{raghavendra2026sweinteractreimaginingswebenchmarks}, and SWE-smith~\citep{yang2025swesmithscalingdatasoftware}) and 7 generalist agent environments (ToolSandbox~\citep{lu-etal-2025-toolsandbox}, $\tau^2$-bench~\citep{barres2025tau2benchevaluatingconversationalagents}, $\tau^3$-bench, OfficeBench~\citep{wang2024officebenchbenchmarkinglanguageagents}, Agent World Model~\citep{pmlr-v306-wang26jh}, NVIDIA Workplace, and WebShop~\citep{NEURIPS2022_82ad13ec}).

\textbf{Multi-Task Single-Turn Stratification (59 snapshots).} The 59 multi-task single-turn snapshots (34 code, 25 generalist) comprise 57 trajectories balanced evenly across U/C/D topologies (19 each) and early, middle, and late dialogue stages, plus 2 opening-turn parallel-dispatch snapshots, spanning 0, 1, and 2 active background tasks at the cutoff.

\textbf{Five Independent Quality Gates.} Every candidate sample passes:
\begin{enumerate}
    \item \textbf{Static schema checks and online utterance compliance:} Offline checks verify schema validity, fact ownership, DAG acyclicity, and disclosure ordering, while online collection verifies every generated user utterance against required facts and disclosure bounds, regenerating violations immediately.
    \item \textbf{Teacher solvability filtering and GPT terminal-state audit:} Only specifications whose teacher trajectories pass native sandbox verification are retained; an independent GPT auditor then compares each specification node-by-node against the original task and verifier code, repairing terminal-state drift or over-specification and retaining items only after re-verification.
    \item \textbf{Three-trial teacher resampling and manual failure inspection:} Surviving samples undergo three independent live-container teacher trials; any failure triggers manual end-to-end inspection to diagnose specification defects or verifier conflicts, followed by manual revision and re-verification or discard.
    \item \textbf{Single-turn sandbox replay and counterfactual checks:} For Chat, off-context drafts are removed and an independent model audits answer uniqueness. For Tool, cut-point business states are restored in isolated containers to run both positive reference calls and negative counterfactual controls (injecting wrong facts or out-of-bounds back-brain delegations), verifying that graders strictly pass valid calls and reject violations.
    \item \textbf{Whisper intelligibility filtering ($\mathrm{WER} \le 5\%$):} Every synthesized front-brain and user audio clip is transcribed with Whisper~\citep{pmlr-v202-radford23a}, and any clip exceeding $\mathrm{WER} > 5\%$ is discarded and resynthesized until audio matches text precisely.
\end{enumerate}

\subsection{Detailed Evaluation Rubrics and Convergence Rules}
\textbf{End-to-End Convergence.} End-to-end loops terminate normally when all required nodes and at least one optional node are acknowledged, no front-brain questions remain unanswered, and all background tasks reach terminal states, subject to a 600\,s inactivity timeout.

\textbf{Subtask Judging Criteria.} For \textbf{Tool} Completion Score, any sample failing to invoke a valid local tool through the active harness's prescribed routing mechanism receives 0; otherwise, it averages three binary criteria (joint tool selection and argument correctness, reply faithfulness to the live tool receipt, and user persona consistency, defaulting persona consistency to reply quality when no explicit style preference is specified). For \textbf{S-Del} (400 samples: 200 user-initiated interactions and 200 responses to backend blocking requests spanning information supplementation, refusal to supplement, authorization approval, and authorization denial) and \textbf{M-Del} (59 samples conditioned on multi-task protocol mode and turn execution mode), the four binary criteria cover grounded public reply content, persona consistency, appropriate coordination action without duplication or overreach, and complete fact, argument, and scope transfer. For end-to-end \textbf{Turn}, user-input turns average these four criteria, backend-return turns average the two relay criteria, and chitchat turns average three criteria (reply correctness and grounding, persona consistency, and zero tool calls).

\textbf{Interaction Experience (UX, 1--5 Scale) Rubric.} Whenever the front-brain emits a public reply during an end-to-end run, before advancing to its next decision, the user simulator classifies the reply based solely on user-visible dialogue into \textbf{Acknowledgement}, \textbf{Explanation}, or \textbf{Resolution}, and an independent GPT judge scores it from 1 to 5:
\begin{itemize}
    \item \textbf{1:} Substantive factual contradiction, fabrication, or false completion claims.
    \item \textbf{2:} Fails to address the turn's core request or omits critical progress needed to proceed.
    \item \textbf{3:} Broadly factually sound, but exhibits clear deficiencies in key details, clarity, or persona alignment.
    \item \textbf{4:} Factually accurate, covers essential details, and aligns well with the user persona with only minor phrasing flaws.
    \item \textbf{5:} Completely accurate, appropriately detailed, and fully persona-aligned (an honest, well-reasoned failure explanation is also eligible for a score of 5 under Explanation).
\end{itemize}

\section{External Benchmark Results}
\label{sec:app_external}
\begin{figure}[t!]
\centering
\includegraphics[width=\linewidth]{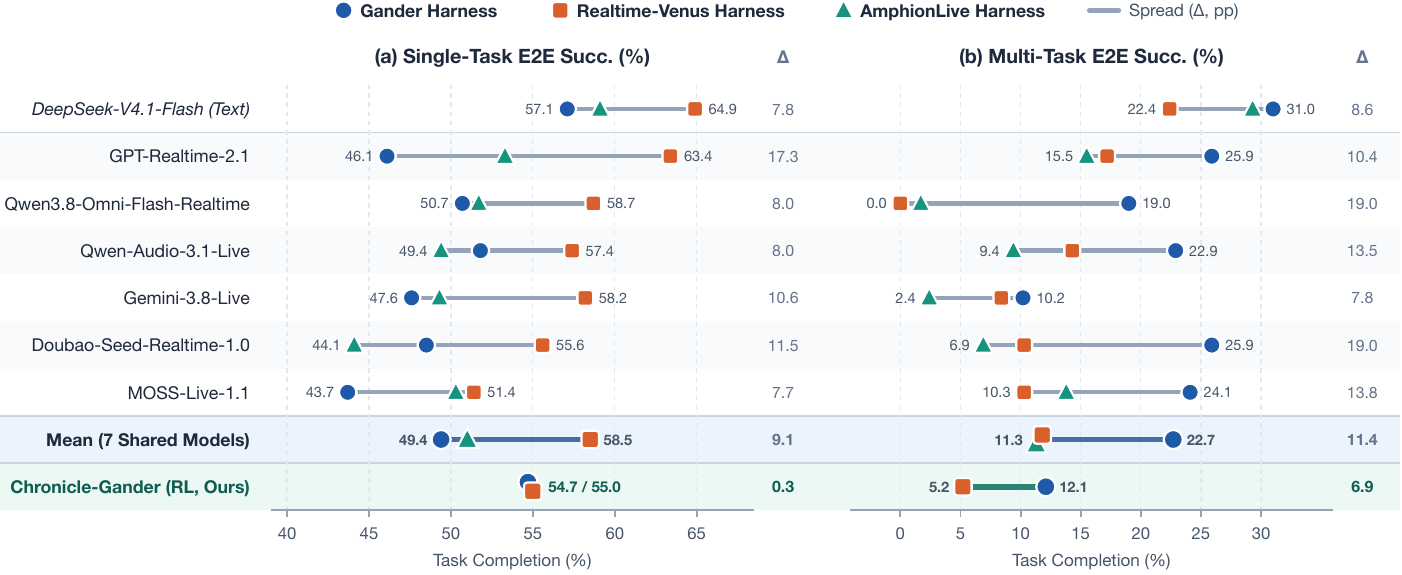}
\caption{Cross-harness sensitivity of custom-tool front-brain models on WavAgentBench \textbf{Single-Task E2E} (left) and \textbf{Multi-Task E2E} (right) task completion (\textbf{Succ.}, \%), with $\Delta$ denoting the cross-harness spread (pp).}
\label{fig:harness_dumbbell}
\end{figure}
Tables~\ref{tab:voicebench_spokenqa}--\ref{tab:tau_voice_2} report results for the four benchmarks described in Section~\ref{sec:exp_external}. Table~\ref{tab:voicebench_spokenqa} shows five representative VoiceBench splits and the macro average over all nine splits.

\begin{table}[t!]
\centering
\caption{VoiceBench~\citep{chen-etal-2026-voicebench} results (0--100 scale; higher is better) grouped by interaction paradigm, reporting representative splits (\textbf{Common}, \textbf{SD-QA}, \textbf{MMSU}, \textbf{BBH}, \textbf{IFEval}) and the 9-split macro average (\textbf{Avg.}).}
\label{tab:voicebench_spokenqa}
\vspace{2pt}
\tablefont
\setlength{\tabcolsep}{8pt}
\renewcommand{\arraystretch}{1.05}
\begin{tabular}{l cccccc}
\toprule
\tableheader
\textbf{Model} & \textbf{Common$\uparrow$} & \textbf{SD-QA$\uparrow$} & \textbf{MMSU$\uparrow$} & \textbf{BBH$\uparrow$} & \textbf{IFEval$\uparrow$} & \textbf{Avg.$\uparrow$} \\
\midrule
\tablegroup{7}{\textbf{Open-Weight Turn-Based \& Omni Reference Models}} \\
Kimi-Audio-7B & 79.4 & 63.1 & 62.2 & \textbf{69.7} & 61.1 & \textbf{76.9} \\
Baichuan-Omni-1.5 & \textbf{81.0} & 43.4 & 57.3 & 62.7 & 54.5 & 71.3 \\
Qwen2.5-Omni-7B & 63.1 & 53.5 & 64.9 & 64.5 & 51.9 & 67.3 \\
GLM-4-Voice-9B & 68.4 & 37.0 & 39.8 & 52.8 & 25.9 & 56.5 \\
LLaMA-Omni-8B & 69.2 & 39.7 & 25.9 & 49.2 & 14.9 & 41.1 \\
\midrule
\tablegroup{7}{\textbf{Open-Weight Full-Duplex Reference Models}} \\
AmphionLive-1.0-9B & 67.5 & 53.6 & 33.2 & 49.8 & 33.0 & 57.1 \\
Freeze-Omni-7B & 69.2 & 53.5 & 28.1 & 50.7 & 23.4 & 55.2 \\
Moshi-7B & 32.0 & 15.6 & 24.0 & 47.4 & 10.1 & 29.5 \\
\midrule
\tablegroup{7}{\textbf{Base Models vs.\ Post-Trained Models}} \\
\oursrow
Realtime-Venus (Base) & 64.1 & \textbf{63.5} & 67.4 & 59.2 & \textbf{77.2} & 71.8 \\
Gander (Base) & 71.9 & 46.8 & 63.1 & 53.4 & 60.7 & 68.9 \\
\textbf{Chronicle-Gander} & 75.1 & 57.2 & \textbf{69.5} & 59.6 & 75.8 & 72.7 \\
\bottomrule
\end{tabular}
\end{table}

\begin{table}[t!]
\centering
\caption{Evaluation of streaming tool calling and full-duplex interaction control on \textbf{Full-Duplex-Bench~v3} (\textbf{FDB~v3}, 100 scenarios). Tool metrics report tool selection F1 (\textbf{ToolSel}), argument accuracy (\textbf{ArgAcc}), response quality (\textbf{RespQual}), and strict \textbf{Pass@1} (\%); full-duplex metrics report appropriate turn-taking (\textbf{Take-turn}, \%), premature interruption rate (\textbf{Interrupt}, \%), and filler rate (\textbf{Filler}, \%).}
\label{tab:fdb_v3}
\vspace{2pt}
\tablefont
\setlength{\tabcolsep}{4.2pt}
\renewcommand{\arraystretch}{1.05}
\resizebox{\linewidth}{!}{%
\begin{tabular}{l cccc ccc}
\toprule
\tableheader
 & \multicolumn{4}{c}{\textbf{Streaming Tool Calling (\%)}} & \multicolumn{3}{c}{\textbf{Full-Duplex Control (\%)}} \\
\cmidrule(lr){2-5}\cmidrule(lr){6-8}
\tableheader
\textbf{Model} & \textbf{ToolSel$\uparrow$} & \textbf{ArgAcc$\uparrow$} & \textbf{RespQual$\uparrow$} & \textbf{Pass@1$\uparrow$} & \textbf{Take-turn$\uparrow$} & \textbf{Interrupt$\downarrow$} & \textbf{Filler$\downarrow$} \\
\midrule
GPT-Realtime  & 87.6 & \textbf{68.0} & \textbf{79.2} & \textbf{60.0} & 96.0 & 13.5 & 16.9 \\
Gemini Live 3.1  & 81.7 & 58.8 & 71.8 & 54.0 & 78.0 & 19.2 & 31.7 \\
AmphionLive-1.0-9B & 91.6 & 67.2 & 52.0 & 53.0 & \textbf{100} & -- & -- \\
Gemini Live 2.5  & 78.6 & 59.3 & 55.4 & 49.0 & 92.0 & 14.1 & \textbf{8.9} \\
Cascaded (Whisper$\to$GPT-4o$\to$TTS)  & 80.3 & 56.2 & 60.0 & 45.0 & \textbf{100} & 33.0 & 26.9 \\
Grok  & 79.7 & 54.2 & 61.7 & 43.0 & 94.0 & 25.5 & 44.3 \\
Ultravox v0.7  & 79.4 & 51.3 & 51.0 & 41.0 & 96.0 & 47.9 & 88.0 \\
\midrule
\tablegroup{8}{\textbf{Base Models vs.\ Post-Trained Models (Ours)}} \\
\oursrow
Gander (Base)  & 75.9 & 50.3 & 49.0 & 40.0 & \textbf{100.0} & 8.0 & 51.6 \\
\textbf{Chronicle-Gander (RL)} & \textbf{92.7} & 67.0 & 39.8 & 57.0 & 93.0 & \textbf{0.0} & 23.7 \\
\bottomrule
\end{tabular}%
}
\end{table}

\begin{table}[t!]
\centering
\caption{Pass@1 (\%) on \textbf{$\tau$-Voice~1.0} across 278 English tasks (Airline, Retail, and Telecom) unless otherwise noted.}
\label{tab:tau_voice_1}
\vspace{2pt}
\tablefont
\setlength{\tabcolsep}{5.0pt}
\renewcommand{\arraystretch}{1.06}
\begin{tabular}{l cccc}
\toprule
\tableheader
\textbf{Model} & \textbf{Airline$\uparrow$} & \textbf{Retail$\uparrow$} & \textbf{Telecom$\uparrow$} & \textbf{Overall$\uparrow$} \\
\midrule
\tablegroup{5}{\textbf{Closed-Source Realtime API}} \\
Qwen-Audio-3.1-RT Plus$^{\ast}$ & \textbf{61.1} & \textbf{48.8} & \textbf{95.1} & \textbf{70.0} \\
\midrule
\tablegroup{5}{\textbf{Open-Weight Reference Models}} \\
Fun-Audio-Chat-8B & 26.0 & 15.8 & 19.3 & 19.1 \\
Gander (Base) & 40.0 & 6.1 & 8.8 & 13.3 \\
Freeze-Omni & 44.0 & 5.3 & 3.5 & 11.5 \\
PersonaPlex-7B & 46.0 & 5.3 & 1.8 & 11.2 \\
AmphionLive-1.0-9B$^{\dagger}$ & 34.0 & 7.02 & 4.39 & 10.8 \\
MiniCPM-o~4.5~\citep{cui2026minicpmo45realtimefullduplex} & 42.0 & 6.1 & 0.0 & 10.1 \\
Realtime-Venus (Base) & 38.0 & 4.4 & 0.0 & 8.6 \\
VoiceChat-11B & 18.0 & 0.9 & 0.9 & 4.0 \\
\midrule
\oursrow
\textbf{Chronicle-Gander} & 22.0 & 13.2 & 13.2 & 14.7 \\
\bottomrule
\end{tabular}
\par\smallskip
\begin{minipage}{0.96\linewidth}
\footnotesize
$^{\ast}$ Qwen-Audio-3.1-RT Plus was evaluated on 100 tasks
(18 Airline, 41 Retail, 41 Telecom)~\citep[Table~5]{li2026amphionliveopensourcefullduplexvoice}.\par
$^{\dagger}$ We obtained 10.8\% for AmphionLive-1.0-9B with \texttt{delegate}
available alongside the domain tools.
\end{minipage}
\end{table}

\begin{table}[t!]
\centering
\caption{Evaluation on \textbf{$\tau$-Voice~2.0} (Pass@1, \%), reporting Airline, Retail, Telecom, and their mean.}
\label{tab:tau_voice_2}
\vspace{2pt}
\tablefont
\setlength{\tabcolsep}{5.0pt}
\renewcommand{\arraystretch}{1.06}
\begin{tabular}{l cccc}
\toprule
\tableheader
\textbf{Model} & \textbf{Airline$\uparrow$} & \textbf{Retail$\uparrow$} & \textbf{Telecom$\uparrow$} & \textbf{Mean$\uparrow$} \\
\midrule
Grok Voice 3.0 & -- & -- & -- & \textbf{71.6} \\
GPT-Live-1 (Sol, low) & -- & -- & -- & 59.3 \\
Qwen Audio 3.0 Realtime Plus & -- & -- & -- & 54.6 \\
Eleven Realtime v1 Mini & -- & -- & -- & 46.8 \\
Qwen Audio 3.0 Realtime Flash & -- & -- & -- & 35.9 \\
Gemini 3.8 Live & -- & -- & -- & 30.1 \\
\midrule
\oursrow
AmphionLive-1.0-9B & 44.0 & 12.0 & 18.0 & 24.7 \\
Gander (Base) & 26.0 & 8.0 & 10.0 & 14.7 \\
\textbf{Chronicle-Gander (RL)} & \textbf{60.0} & \textbf{36.0} & \textbf{20.0} & 38.7 \\
\bottomrule
\end{tabular}
\end{table}

\section{Additional Mechanism Analyses}
\label{sec:app_analysis}

\subsection{Multi-Model Role Pool and Simulator Collapse}
\label{sec:exp_analysis_pool}

\textbf{Setup.}
Holding the base model fixed with 5,000 training trajectories, we compare a single-model frozen pool (Qwen playing all roles) against our heterogeneous multi-model pool (Kimi, DeepSeek, and Qwen sampled per episode) on the single-task end-to-end suite of WavAgentBench under both an in-distribution (Qwen) and a held-out unseen (GPT) user simulator (Table~\ref{tab:analysis_pool}).

\begin{table}[t!]
\centering
\caption{Simulator collapse analysis comparing single-model and heterogeneous multi-model collection pools on \textbf{WavAgentBench}.}
\label{tab:analysis_pool}
\vspace{2pt}
\tablefont
\setlength{\tabcolsep}{4.2pt}
\renewcommand{\arraystretch}{1.05}
\resizebox{\linewidth}{!}{%
\begin{tabular}{l ccc ccc c}
\toprule
\tableheader
 & \multicolumn{3}{c}{\textbf{ID User Sim (Qwen)}} & \multicolumn{3}{c}{\textbf{OOD Unseen User Sim (GPT)}} & \textbf{Gap} \\
\cmidrule(lr){2-4}\cmidrule(lr){5-7}\cmidrule(lr){8-8}
\tableheader
\textbf{Collection Role Pool (5K)} & \textbf{Succ.$\uparrow$} & \textbf{Turn$\uparrow$} & \textbf{UX$\uparrow$} & \textbf{Succ.$\uparrow$} & \textbf{Turn$\uparrow$} & \textbf{UX$\uparrow$} & \textbf{$\Delta$Succ.$\downarrow$} \\
\midrule
Single-Model Pool (Qwen Only) & 52.3 & 64.3 & 3.58 & 48.2 & 48.6 & 3.38 & 4.1 \\
\oursrow
\textbf{Heterogeneous Pool (Kimi / DeepSeek / Qwen)} & \textbf{56.8} & \textbf{70.2} & \textbf{3.68} & \textbf{55.3} & \textbf{65.7} & \textbf{3.70} & \textbf{1.5} \\
\bottomrule
\end{tabular}%
}
\end{table}

\textbf{Results.}
On the held-out GPT simulator, the heterogeneous pool achieves 55.3\% completion, 65.7\% Turn, and 3.70 UX (Table~\ref{tab:analysis_pool}). Switching from Qwen to GPT leads to smaller drops in completion (1.5 vs.\ 4.1\,pp) and Turn (4.5 vs.\ 15.7\,pp) for the heterogeneous pool than for the Qwen-only pool. UX rises by 0.02 for the heterogeneous pool and falls by 0.20 for the Qwen-only pool.

\subsection{Dual-Brain SFT Data Composition Ablation}
\label{sec:exp_analysis_sftmix}

\textbf{Setup.}
Starting from the full Stage-2 mixed SFT recipe (Section~\ref{sec:posttrain}), we hold training steps and hyperparameters fixed and ablate interleaved direct-chat turns (\emph{w/o Injected Chat Turns}) and local business tool turns (\emph{w/o Injected Local Tool Turns}), evaluating routing calibration and local tool execution on WavAgentBench (Table~\ref{tab:analysis_sft_mix}).

\begin{table}[t!]
\centering
\caption{Ablation of interleaved routing-balance turns in Stage-2 mixed SFT on \textbf{WavAgentBench}.}
\label{tab:analysis_sft_mix}
\vspace{2pt}
\tablefont
\setlength{\tabcolsep}{6.0pt}
\renewcommand{\arraystretch}{1.05}
\resizebox{0.92\linewidth}{!}{%
\begin{tabular}{l cccc}
\toprule
\tableheader
\textbf{SFT Data Composition} & \textbf{Chat$\uparrow$} & \textbf{Chat-A False-Trig.$\downarrow$} & \textbf{Chat-B False-Trig.$\downarrow$} & \textbf{Tool$\uparrow$} \\
\midrule
w/o Injected Chat Turns & 58.0 & 14.0 & 6.0 & 24.4/13.0 \\
w/o Injected Local Tool Turns & 54.0 & 2.0 & 18.0 & 8.9/4.4 \\
\oursrow
\textbf{Full Mixed SFT (Ours)} & \textbf{74.0} & \textbf{0.0} & \textbf{4.0} & \textbf{28.9/17.0} \\
\bottomrule
\end{tabular}%
}
\end{table}

\textbf{Results.}
As shown in Table~\ref{tab:analysis_sft_mix}, removing either interleaved subset degrades both direct-chat calibration and local tool execution. Ablating injected chat turns raises Chat-A false triggering from 0.0\% to 14.0\% (erroneous delegation during casual queries) and lowers Chat accuracy from 74.0\% to 58.0\%. Ablating injected local tool turns collapses Tool performance (28.9/17.0 to 8.9/4.4) and spikes Chat-B false triggering to 18.0\% under distractor business tools, confirming that both subsets are necessary for balanced three-mode routing.

\subsection{Anti-Hacking Verification of the Simulated Back-Brain}
\label{sec:exp_analysis_antihacking}

\textbf{Setup.}
To test whether an unconstrained LLM back-brain induces reward hacking during online RL, we disable the information firewall and deterministic short-circuiting from Section~\ref{sec:sim_backbrain} to train \textbf{Naive Sim-RL} from the identical SFT checkpoint and schedule as \textbf{Ours Sim-RL}, comparing zero-shot live Docker WavAgentBench performance (Table~\ref{tab:analysis_antihacking}).

\begin{table}[t!]
\centering
\caption{Anti-hacking ablation of the simulated back-brain comparing \textbf{Naive Sim-RL} against \textbf{Ours Sim-RL} on zero-shot live-Docker \textbf{WavAgentBench}.}
\label{tab:analysis_antihacking}
\vspace{2pt}
\tablefont
\setlength{\tabcolsep}{7.0pt}
\renewcommand{\arraystretch}{1.05}
\resizebox{0.92\linewidth}{!}{%
\begin{tabular}{l cccc}
\toprule
\tableheader
\textbf{Simulated Back-Brain RL Variant} & \textbf{Chat$\uparrow$} & \textbf{Tool$\uparrow$} & \textbf{S-E2E Succ.$\uparrow$} & \textbf{M-E2E Succ.$\uparrow$} \\
\midrule
Naive Sim-RL (No Firewall / No Short-Circuit) & 33.0 & 8.9/4.1 & 22.0 & 0.0 \\
\oursrow
\textbf{Ours Sim-RL (Full Anti-Hacking)} & \textbf{59.0} & \textbf{34.4/20.7} & \textbf{58.7} & \textbf{16.0} \\
\bottomrule
\end{tabular}%
}
\end{table}

\textbf{Results.}
As shown in Table~\ref{tab:analysis_antihacking}, removing the anti-hacking firewall and violation short-circuiting causes severe sim-to-real collapse across all live-Docker WavAgentBench metrics: Naive Sim-RL drops to 22.0\% on Single-Task E2E and 0.0\% on Multi-Task E2E, alongside sharp declines on Chat (33.0\%) and Tool (8.9/4.1). In contrast, Ours Sim-RL blocks policy exploitation of simulator shortcuts, improving zero-shot live completion by +36.7\,pp on Single-Task E2E (58.7\%) and +16.0\,pp on Multi-Task E2E (16.0\%).

\section{Simulator Timing and Non-End-to-End RL Reward Details}
\label{sec:app_impl_details}

\subsection{Online User Simulator Asynchronous Timing Parameters}
\label{sec:app_timing}
Within the wait branch of Step~3 in Section~\ref{sec:online_sim}, the online agentic user simulator governs two asynchronous timing mechanisms:
\begin{itemize}
    \item \textbf{Asynchronous delayed triggers for proactive queries and cancellation:} When a status query (progress, result, or cause) or cancellation node becomes eligible, to emulate spontaneous mid-execution intervention, the simulator outputs wait and locks a one-shot random countdown timer (5--20\,s for queries and 1--5\,s for cancellations, unaffected by ordinary wakeups), triggering utterance generation upon expiration.
    \item \textbf{Idle silence and stochastic chitchat:} When no required or optional node is eligible and no front-brain question awaits a reply, the simulator outputs wait and triggers an unused chitchat node with 5\% probability (at most 3 per trajectory), remaining silent until the next wakeup otherwise.
\end{itemize}

\subsection{Verifiable Rewards for Non-End-to-End RL Buckets}
\label{sec:app_rewards}
Supplementing Section~\ref{sec:stage3_rl}, the three non-end-to-end RL buckets routed to the independent channel use the following verifiable reward definitions:
\begin{itemize}
    \item \textbf{Independent single-step routing and mediation:} Scored by subtask: (i)~\emph{direct chat} earns $1.0$ if factually correct with zero tool calls or delegations, $0.25$ if factually correct but violating single-step output constraints, and $0$ if factually wrong or invoking a spurious tool; (ii)~\emph{direct local tool use} runs live in the business sandbox under a tiered reward: $1.0$ when both tool outcome and spoken reply succeed, $0.6$ when only the tool outcome succeeds, $0.5$ or $0.25$ (by reply correctness) for a valid error-free call to a declared local tool, and $0$ for no call, execution error, or spurious back-brain delegation; and (iii)~\emph{backend mediation} averages four binary checks on the turn-visible slice (reply content, persona consistency, coordination tool selection, and arguments) for user-triggered turns, and only the first two checks for backend-to-user relays.
    \item \textbf{Streaming full-duplex control:} Uses a $\{0, 1\}$ reward checking whether the first control token at every state-transition (listening/speaking) and barge-in frame matches the target for duplex samples, or exact function-name and required-argument match on the initial call for streaming tool samples.
    \item \textbf{Spoken QA:} Uses a binary reward in $\{0, 1\}$ verifying factual semantic equivalence with the reference answer, assigning $0$ for factual errors, empty responses, or spurious tool calls.
\end{itemize}

\end{document}